\def\RebuildFinal{}
\documentclass[journal=accacs,manuscript=article]{achemso}

\usepackage[T1]{fontenc}
\usepackage{booktabs}
\usepackage{amsfonts}
\usepackage{nicefrac}
\usepackage{microtype}
\usepackage{graphicx}
\usepackage{longtable}
\usepackage{setspace}
\usepackage{tabularx}
\newcolumntype{Y}{>{\raggedright\arraybackslash}X}
\newcolumntype{P}[1]{>{\raggedright\arraybackslash}p{#1}}
\newcommand{\tableformat}{\fontsize{10}{12}\selectfont
  \setlength{\tabcolsep}{4pt}\renewcommand{\arraystretch}{1.16}}
\newcommand{\tablenote}[1]{\par\vspace{3pt}\noindent
  \begin{minipage}{\linewidth}\raggedright\fontsize{10}{12}\selectfont
  #1\end{minipage}}
\usepackage{amsmath}
\usepackage{amssymb}
\usepackage{lscape}
\usepackage{siunitx}
\usepackage[table]{xcolor}
\usepackage{float}
\usepackage[section]{placeins}
\usepackage{cleveref} 

\ifdefined\RebuildFinal
  \newcommand{\todo}[1]{}
\else
  \newcommand{\todo}[1]{\textcolor{orange}{\textbf{[TODO:}~\textit{#1}\textbf{]}}}
\fi

\SectionNumbersOn

\graphicspath{ {./images/} }

\newcommand{\pvec}{\mathbf{p}}

\newcommand{\cov}{\boldsymbol{\Sigma}}

\providecommand{\cmark}{\checkmark}
\providecommand{\xmark}{---}

\title{Parameter identifiability in inverse microkinetic modeling: a synthetic multimodal benchmark}

\author{Gabriel S. Gusm\~{a}o}
\affiliation{School of Chemical \& Biomolecular Engineering, Georgia Institute of Technology, Atlanta, GA 30332, United States}
\author{Neung-Kyung Yu}
\affiliation{School of Chemical \& Biomolecular Engineering, Georgia Institute of Technology, Atlanta, GA 30332, United States}
\author{Andrew J. Medford}
\email{ajm@gatech.edu}
\affiliation{School of Chemical \& Biomolecular Engineering, Georgia Institute of Technology, Atlanta, GA 30332, United States}


\newcommand{\pnMechCoDEOne}{-0.22} 
\newcommand{\pnMechCoDEThree}{-1.58} 
\newcommand{\pnMechCoDETwo}{-1.29} 
\newcommand{\pnMechCoEafThree}{0.75} 
\newcommand{\pnMechCoEafTwo}{0.98} 
\newcommand{\pnMechCoEarOne}{0.22} 
\newcommand{\pnMechCoEarThree}{2.33} 
\newcommand{\pnMechCoEarTwo}{2.27} 
\newcommand{\pnMechRwgsDEFive}{-0.69} 
\newcommand{\pnMechRwgsDEFour}{-0.44} 
\newcommand{\pnMechRwgsDEOne}{-0.31} 
\newcommand{\pnMechRwgsDESeven}{+0.14} 
\newcommand{\pnMechRwgsDESix}{-0.49} 
\newcommand{\pnMechRwgsDEThree}{-2.08} 
\newcommand{\pnMechRwgsDETwo}{-1.13} 
\newcommand{\pnMechRwgsEafFive}{0.95} 
\newcommand{\pnMechRwgsEafSeven}{1.11} 
\newcommand{\pnMechRwgsEafSix}{0.73} 
\newcommand{\pnMechRwgsEarFive}{1.64} 
\newcommand{\pnMechRwgsEarFour}{0.44} 
\newcommand{\pnMechRwgsEarOne}{0.31} 
\newcommand{\pnMechRwgsEarSeven}{0.97} 
\newcommand{\pnMechRwgsEarSix}{1.22} 
\newcommand{\pnMechRwgsEarThree}{2.08} 
\newcommand{\pnMechRwgsEarTwo}{1.13} 
\newcommand{\pnFimCovWeakPct}{62} 
\newcommand{\pnFimCrossPLean}{0.0307} 
\newcommand{\pnFimCrossPMaxSens}{0.003} 
\newcommand{\pnFimCrossThetaLean}{0.844} 
\newcommand{\pnFimCrossThetaRich}{0.989} 
\newcommand{\pnFimEOneStrongPct}{66} 
\newcommand{\pnFimSpanDecades}{11} 
\newcommand{\pnFimStrongExp}{8} 
\newcommand{\pnFimStrongMant}{3.30} 
\newcommand{\pnFimWeakExp}{-3} 
\newcommand{\pnFimWeakMant}{1.8} 

\newcommand{\pnCoFitEaTwoMultiT}{1.019} 
\newcommand{\pnCoFitEyringAnalytic}{0.0428} 
\newcommand{\pnCoFitEyringOffset}{0.038} 
\newcommand{\pnCoFitLFourChi}{0.981} 
\newcommand{\pnCoFitLFourDEaThree}{0.072} 
\newcommand{\pnCoFitLFourDEaThreeSD}{0.086} 
\newcommand{\pnCoFitLFourDEaTwo}{0.038164} 
\newcommand{\pnCoFitLFourDEaTwoSD}{0.000003} 
\newcommand{\pnCoFitLFourReturned}{5} 
\newcommand{\pnCoFitLOneChi}{0.574} 
\newcommand{\pnCoFitLOneDEaThree}{0.134} 
\newcommand{\pnCoFitLOneDEaThreeSD}{0.072} 
\newcommand{\pnCoFitLOneDEaTwo}{0.011} 
\newcommand{\pnCoFitLOneDEaTwoSD}{0.013} 
\newcommand{\pnCoFitLOneReturned}{5} 
\newcommand{\pnCoFitLThreeChi}{1.026} 
\newcommand{\pnCoFitLThreeDEaThree}{0.134} 
\newcommand{\pnCoFitLThreeDEaThreeSD}{0.071} 
\newcommand{\pnCoFitLThreeDEaTwo}{0.03816} 
\newcommand{\pnCoFitLThreeDEaTwoSD}{0.00001} 
\newcommand{\pnCoFitLThreeReturned}{5} 
\newcommand{\pnEEightInventoryPct}{0.385} 
\newcommand{\pnEEightThetaCO}{98.9} 
\newcommand{\pnEEightWashoutSigma}{0.074} 

\newcommand{\pnRwgsFitBoxEa}{0.6} 
\newcommand{\pnRwgsFitBoxLnA}{5} 
\newcommand{\pnRwgsFitEaFiveTrue}{0.952} 
\newcommand{\pnRwgsFitEaSevenTrue}{1.110} 
\newcommand{\pnRwgsFitEaSixTrue}{0.730} 
\newcommand{\pnRwgsFitLnATrue}{30.38} 
\newcommand{\pnRwgsFitRFiveDEaFree}{-0.00227} 
\newcommand{\pnRwgsFitRFiveDEaPrior}{-0.00226} 
\newcommand{\pnRwgsFitRFiveDlnAFree}{0.0365} 
\newcommand{\pnRwgsFitRFiveDlnAPrior}{0.0362} 
\newcommand{\pnRwgsFitRFiveSDFree}{0.000010} 
\newcommand{\pnRwgsFitRFiveSDPrior}{0.000002} 
\newcommand{\pnRwgsFitRSevenDEaFree}{-0.584} 
\newcommand{\pnRwgsFitRSevenDEaPrior}{-0.551} 
\newcommand{\pnRwgsFitRSevenDlnAFree}{4.38} 
\newcommand{\pnRwgsFitRSevenDlnAPrior}{3.0\times10^{-5}} 
\newcommand{\pnRwgsFitRSevenSDFree}{0.014} 
\newcommand{\pnRwgsFitRSevenSDPrior}{0.074} 
\newcommand{\pnRwgsFitRSixDEaFree}{-0.436} 
\newcommand{\pnRwgsFitRSixDEaPrior}{-0.428} 
\newcommand{\pnRwgsFitRSixDlnAFree}{5.0} 
\newcommand{\pnRwgsFitRSixDlnAPrior}{2.5\times10^{-5}} 
\newcommand{\pnRwgsFitRSixSDFree}{0.025} 
\newcommand{\pnRwgsFitRSixSDPrior}{0.087} 

\newcommand{\pnCoUpperSquared}{0.852} 
\newcommand{\pnRwgsHiFree}{0.957} 
\newcommand{\pnRwgsHiPenalty}{0.957} 
\newcommand{\pnRwgsLoFree}{0.933} 
\newcommand{\pnRwgsLoFreeBracketHi}{0.935} 
\newcommand{\pnRwgsLoFreeBracketLo}{0.925} 
\newcommand{\pnRwgsLoPenalty}{0.941} 

\newcommand{\pnDesignFrontDiagCommonMax}{14.6} 
\newcommand{\pnDesignFrontDiagCommonMin}{3.95} 
\newcommand{\pnDesignFrontDiagLawMax}{6.77} 
\newcommand{\pnDesignFrontDiagLawMin}{3.48} 
\newcommand{\pnDesignFrontProjLawMin}{11.3} 
\newcommand{\pnDesignLadderEightHundredRSeven}{28.0} 
\newcommand{\pnDesignLadderEightHundredSN}{97} 
\newcommand{\pnDesignLadderEightHundredTof}{87} 
\newcommand{\pnDesignLadderEightHundredXCO}{0.0097} 
\newcommand{\pnDesignLadderSevenFiftyRSeven}{9.9} 
\newcommand{\pnDesignLadderSevenFiftySN}{52} 
\newcommand{\pnDesignLadderSevenFiftyTof}{162} 
\newcommand{\pnDesignLadderSevenFiftyXCO}{0.0052} 
\newcommand{\pnDesignLadderSevenHundredRSeven}{3.6} 
\newcommand{\pnDesignLadderSevenHundredSN}{25} 
\newcommand{\pnDesignLadderSevenHundredTof}{338} 
\newcommand{\pnDesignLadderSevenHundredXCO}{0.0025} 
\newcommand{\pnDesignLadderSixFiftyRSeven}{1.7} 
\newcommand{\pnDesignLadderSixFiftySN}{11} 
\newcommand{\pnDesignLadderSixFiftyTof}{829} 
\newcommand{\pnDesignLadderSixFiftyXCO}{0.0011} 
\newcommand{\pnDesignLadderSixHundredRSeven}{1.2} 
\newcommand{\pnDesignLadderSixHundredSN}{3.6} 
\newcommand{\pnDesignLadderSixHundredTof}{2691} 
\newcommand{\pnDesignLadderSixHundredXCO}{0.00036} 
\newcommand{\pnDesignLadderSixTwentyFiveRSeven}{1.4} 
\newcommand{\pnDesignLadderSixTwentyFiveSN}{6.5} 
\newcommand{\pnDesignLadderSixTwentyFiveTof}{1425} 
\newcommand{\pnDesignLadderSixTwentyFiveXCO}{0.00065} 
\newcommand{\pnDesignTauOHStarSevenHundred}{51.1} 
\newcommand{\pnDesignTauOStarSevenHundred}{1.36} 
\newcommand{\pnDesignWashoutTau}{12.5} 

\newcommand{\pnHarrickCovBoth}{488} 
\newcommand{\pnHarrickCovBothPct}{95.3} 
\newcommand{\pnHarrickKAll}{0.0143} 
\newcommand{\pnHarrickKIr}{0.0114} 
\newcommand{\pnHarrickKMs}{0.0149} 
\newcommand{\pnHarrickPathAllHi}{0.289} 
\newcommand{\pnHarrickPathAllLo}{0.271} 
\newcommand{\pnHarrickPathGcHi}{0.613} 
\newcommand{\pnHarrickPathGcLo}{0.044} 
\newcommand{\pnHarrickPathIrHi}{0.291} 
\newcommand{\pnHarrickPathIrLo}{0.238} 
\newcommand{\pnHarrickPathMsHi}{0.291} 
\newcommand{\pnHarrickPathMsLo}{0.271} 
\newcommand{\pnHarrickPathTruth}{0.284} 
\newcommand{\pnHarrickProfAllHi}{0.0158} 
\newcommand{\pnHarrickProfAllLo}{0.0128} 
\newcommand{\pnHarrickProfIrHi}{0.0153} 
\newcommand{\pnHarrickProfIrLo}{0.00818} 
\newcommand{\pnHarrickProfMsHi}{0.0167} 
\newcommand{\pnHarrickProfMsLo}{0.0132} 
\newcommand{\pnHarrickRmseAll}{0.000742} 
\newcommand{\pnHarrickRmseEarly}{0.00354} 
\newcommand{\pnHarrickRmseIr}{0.00232} 
\newcommand{\pnHarrickRmseLate}{0.00625} 
\newcommand{\pnHarrickRmseMs}{0.000851} 
\newcommand{\pnHarrickRmseReduction}{43} 
\newcommand{\pnHarrickRmseReductionSetTwo}{53} 
\newcommand{\pnHarrickTrajRmse}{0.00623} 

\usepackage{pdfpages}
\begin{document}
\maketitle

\begin{abstract}
Kinetic models are central to understanding mechanisms in heterogeneous catalysis, but a model that fits measured data well can still return the wrong barriers. With a real catalyst this cannot be checked, because the true values are unknown. Here, we generate noisy synthetic data typical of kinetic experiments (outlet gas composition, infrared bands and isotope-switch transients) from two mechanisms with known kinetics and DFT-derived energetics: three-step CO oxidation on Pt and seven-step reverse water-gas shift (RWGS) on Rh(211). A traceable pipeline regenerates every result from public notebooks and can create new synthetic experiments. Comparing fits with the truth shows which barriers each setup recovers. Steady-state gas composition determines only the barrier of the rate-controlling step: the RWGS CO$_2^*$ dissociation barrier is recovered to within 0.003~eV, while the water and hydroxyl dissociation barriers end up to \pnRwgsFitBoxEa~eV below their true values at an equally good fit. Where the data are collected matters: catalyst loadings concentrated near the CO depletion front carry \pnDesignFrontDiagLawMin--\pnDesignFrontDiagLawMax{} times more information about the O$_2$ dissociation barrier than the same number spread over the bed. Infrared bands help only where coverage is not saturated. An isotope switch reports surface kinetics only if the labeled surface pool is large and exchanges slowly relative to gas washout; otherwise it measures the residence time of the cell. When the switch does report the kinetics, moving four spectra from the plateau to the rise of the label reduces the error in the desorption rate constant by \pnHarrickRmseReduction--\pnHarrickRmseReductionSetTwo\%. From these results we derive a checklist for choosing conditions and sampling times and a simple test of whether a reported barrier is determined by the data. The results illustrate that synthetic experiments and identifiability analysis can show what a measurement will reveal before it is made.
\end{abstract}

\section{Introduction}
\label{sec:intro}

Predicting catalytic activity from first principles links models across length and time scales~\cite{Bruix2019FirstPrinciplesMultiscale,Chen2021ComputationalMethods,Morandi2026EndToEndReactivity,Salciccioli2011ABehavior,Marin2021KineticsScale}. Atomistic calculations give adsorption energies and barriers~\cite{Hansen1999ModelingSimulation,Ulissi2017a,Chanussot2021OpenCatalyst}, scaling relations carry them across materials~\cite{Abild-Pedersen2007,Bligaard2004,Greeley2016a}, microkinetic models turn rate constants into net rates~\cite{VanSanten1997MolecularReactions,Medford2015b,Motagamwala2020MicrokineticDesign}, and reactor models translate the kinetics into outlet compositions, surface spectra and isotope transients~\cite{Kreitz2023AutomatedGeneration,Medford2018}. The experimentalist faces the inverse question: given a set of measurements, which kinetic parameters do the data determine, and which remain free? This is the identifiability question~\cite{Bellman1970StructuralIdentifiability,Bard1974NonlinearParameter,raue2009,Simpson2026ParameterIdentifiability}. Structural identifiability asks whether different parameter values can give identical noise-free observations; practical identifiability (also called estimability~\cite{McLean2012Estimability}) asks how tightly finite, noisy data constrain a parameter~\cite{Villaverde2016StructuralIdentifiability,Roelant2010IdentifiabilityData,gutenkunst2007}. This paper is about practical identifiability: whether the data an experiment produces pin down a parameter, and how the choice of conditions changes that.

Sensitivity measures such as the degree of rate control~\cite{Campbell2001,Stegelmann2009,Campbell2017DRC,Foley2020DRCTransient}, apparent activation energies~\cite{Mao2019a} and reaction orders describe how the rate responds to the energetics~\cite{Yang2022DRCAD,Shukla2026Sensitivity}. Sensitivity is necessary for identifiability but not sufficient: two parameters can each change the rate and still compensate for each other. Fitting kinetic parameters to data has a long history~\cite{Dumesic1993MicrokineticsHeterogeneous,Rangarajan2017}, together with the well-known difficulty of determining anything beyond the rate-limiting step~\cite{Vajda1989Identifiability,Prasad2009Assessment,Bhandari2020CombiningCatalysis,sutton2016,Matera2019}. Transient experiments are a promising route to more parameters~\cite{Medford2018}: temporal analysis of products (TAP)~\cite{Gleaves1988TemporalResolution,Morgan2017} pulses resolved the intrinsic kinetics of ethylene epoxidation on silver~\cite{Brandao2024NonSteadyState}; pulsed-flow kinetics combined with transient infrared spectroscopy resolved the state of a Pd catalyst during CO oxidation~\cite{OConnor2025DeterminingState}; and pseudo-random binary sequences of reactant pulses identified the elementary rate constants of CO oxidation~\cite{Wang2025PseudorandomBinary}. Ensemble approaches have also been used to select the first-principles parameter set most consistent with measured data, such as a light-off curve for exhaust-gas oxidation over Pt(111)~\cite{Kreitz2023AutomatedGeneration} or CO$_2$ hydrogenation over Ni~\cite{Kreitz2021Uncertainty}, and similar inversion by forward sampling has been proposed for combining TAP, steady-state isotopic transient kinetic analysis (SSITKA) and operando spectroscopy~\cite{Medford2026ProspectsAI}. SSITKA has long been used to measure surface residence times and the sizes of reacting surface pools~\cite{Shannon1995SSITKA,Ledesma2014SSITKA}, modulation-excitation spectroscopy separates active surface species from spectators~\cite{Urakawa2008MES,Muller2017MES}, and the design of operando spectroscopic cells decides whether their spectra can be compared with kinetics at all~\cite{Meunier2010OperandoCells}. Model-based design of experiments has been used to select conditions that maximize identifiability~\cite{Franceschini2008Model-basedArt,Waldron2020Model-based,Galvanin2013AModels,yonge2024tap,Tian2020Thermochemistry}. Bayesian estimation with priors from first-principles calculations has also been used to quantify the uncertainty of fitted microkinetic parameters and to compare active-site hypotheses~\cite{Walker2018ActiveSites,Savara2020CheKiPEUQ,Walker2020CheKiPEUQ}.

Most of the prior work has focused either on synthetic data for small model systems that lack the complexity of typical mechanisms and measurements, or on real experimental data. With real data the true parameters are unknown, so one cannot tell whether a good fit has recovered them. Here we generate synthetic data from two known mechanisms under realistic conditions: energetics from first-principles calculations made consistent with known thermodynamics~\cite{Kreitz2025UnifyingThermochemistry}, instruments paired only with reactors they can be used with (no spatially resolved coverages from a packed bed), noise on every observable, and synthetic infrared spectra for steady-state and transient spectroscopy. We then fit the data and compare the recovered barriers with the true ones. The analysis is organized by measurement. We show that steady-state gas composition constrains the net rate, and that surface spectroscopy can distinguish coverages that give the same outlet composition. An isotope switch can probe exchange that leaves the net rate unchanged, provided the labeled surface pool holds the label long enough to be seen~\cite{Goguet2004SpectrokineticCatalyst}. For each, we identify which barriers are determined and which choices of conditions and sampling times improve the result. Several of the resulting rules are familiar to experimentalists as rules of thumb; this benchmark tests them against a known answer and puts numbers on them. We find that steady gas data determine the rate-controlling barrier and little else, and that samples near the conversion front carry several times more information than samples spread across the bed. Moreover, infrared bands help only where the coverage is not saturated, and an isotope switch measures surface kinetics only if the labeled pool is large and slow compared with washout. All tests and results are provided in a traceable framework that lets coding agents check every numerical claim in the paper or generate new data. \Cref{sec:guidance} collects the findings as a checklist of suggested practices for experimental design.

\section{Methods}
\label{sec:methods}

\subsection{Benchmark mechanisms}
\label{sec:mechanism}

The CO oxidation mechanism is a three-step Langmuir--Hinshelwood network on one type of Pt site (\cref{tab:coox_mechanism}). O$_2$ dissociation (R2) and the CO$^*$+O$^*$ surface reaction (R3) are activated; CO adsorption is barrierless with a desorption barrier of \pnMechCoEarOne~eV, so the surface is CO-covered under most conditions. Its energies follow the CO-oxidation example distributed with CatMAP~\cite{Medford2015b,Falsig2008TrendsNanoparticles}. This CO binding is much weaker than on real Pt; \cref{sec:res_isotope} shows that the isotope-switch conclusion holds with measured CO exchange kinetics as well.

The RWGS mechanism is a seven-step network on Rh(211) with step sites and a separate hydrogen site type (\cref{tab:rwgs_mechanism}). The reduced network and the CO--O barrier relation for R5 follow Medford \emph{et al.}~\cite{Medford2014f}. Reaction energies come from density functional theory. The Br\o{}nsted--Evans--Polanyi (BEP) relations for the HO--H barrier of R6 and the O--H barrier of R7 are fits to the (211) data of Wang \emph{et al.}~\cite{Wang2011b}, as deposited in Catalysis-Hub~\cite{Winther2019Catalysis-Hub.orgReactions} (Supporting Information, SI, Section~S1). The step energetics are adjusted so that the overall reaction reproduces the gas-phase thermochemistry of RWGS~\cite{NIST2023ChemistryWebBook}, and every reverse rate constant follows from its forward rate constant and reaction free energy. Detailed balance therefore holds by construction, and each reversible step contributes one barrier and one prefactor to the fit. Each site type holds half of the total site inventory. The hydrogen sites act as a reservoir: H$_2$ dissociates without competing with the other adsorbates for vacancies, so the model makes no claim about where H binds on Rh(211). Rates are written per total site, and the two site types are taken as randomly mixed, so a step site neighbours a hydrogen site with the same probability as a site of its own type. A step that uses both site types (R6, R7) therefore has an effective prefactor of half its nominal value per step site, and the model reduces exactly to a single-site model when the two site types are made identical.

\begin{table}[!htbp]
\centering
\caption{Elementary steps and activation energies for CO oxidation on Pt.}
\label{tab:coox_mechanism}
\tableformat
\begin{tabular*}{\linewidth}{@{\extracolsep{\fill}}clccc@{}}
\toprule
\# & Elementary reaction & $E_{a,f}$ (eV) & $E_{a,r}$ (eV) & $\Delta E$ (eV) \\
\midrule
1 & $\text{CO(g)} + {^*} \rightleftharpoons \text{CO}^*$ & 0.00 & \pnMechCoEarOne & $\pnMechCoDEOne$ \\
2 & $\text{O}_2\text{(g)} + 2{^*} \rightleftharpoons 2\text{O}^*$ & \textbf{\pnMechCoEafTwo} & \pnMechCoEarTwo & $\pnMechCoDETwo$ \\
3 & $\text{CO}^* + \text{O}^* \rightleftharpoons \text{CO}_2\text{(g)} + 2{^*}$ & \textbf{\pnMechCoEafThree} & \pnMechCoEarThree & $\pnMechCoDEThree$ \\
\bottomrule
\end{tabular*}
\tablenote{All adsorbates share one site type ($^*$). Bold entries are the fitted forward barriers. $\Delta E=E_{a,f}-E_{a,r}$.}
\end{table}

\begin{table}[!htbp]
\centering
\caption{Elementary steps and activation energies for RWGS on Rh(211).}
\label{tab:rwgs_mechanism}
\tableformat
\begin{tabular*}{\linewidth}{@{\extracolsep{\fill}}clccc@{}}
\toprule
\# & Elementary reaction & $E_{a,f}$ (eV) & $E_{a,r}$ (eV) & $\Delta E$ (eV) \\
\midrule
1 & $\text{CO}_2\text{(g)} + {^*_s} \rightleftharpoons \text{CO}_2{^*_s}$ & 0.00 & \pnMechRwgsEarOne & $\pnMechRwgsDEOne$ \\
2 & $\text{H}_2\text{(g)} + 2{^*_h} \rightleftharpoons 2\text{H}{^*_h}$ & 0.00 & \pnMechRwgsEarTwo & $\pnMechRwgsDETwo$ \\
3 & $\text{CO}\text{(g)} + {^*_s} \rightleftharpoons \text{CO}{^*_s}$ & 0.00 & \pnMechRwgsEarThree & $\pnMechRwgsDEThree$ \\
4 & $\text{H}_2\text{O}\text{(g)} + {^*_s} \rightleftharpoons \text{H}_2\text{O}{^*_s}$ & 0.00 & \pnMechRwgsEarFour & $\pnMechRwgsDEFour$ \\
\midrule
5 & $\text{CO}_2{^*_s} + {^*_s} \rightleftharpoons \text{CO}{^*_s} + \text{O}{^*_s}$ & \textbf{\pnMechRwgsEafFive} & \pnMechRwgsEarFive & $\pnMechRwgsDEFive$ \\
6 & $\text{H}_2\text{O}{^*_s} + {^*_h} \rightleftharpoons \text{OH}{^*_s} + \text{H}{^*_h}$ & \textbf{\pnMechRwgsEafSix} & \pnMechRwgsEarSix & $\pnMechRwgsDESix$ \\
7 & $\text{OH}{^*_s} + {^*_h} \rightleftharpoons \text{O}{^*_s} + \text{H}{^*_h}$ & \textbf{\pnMechRwgsEafSeven} & \pnMechRwgsEarSeven & $\pnMechRwgsDESeven$ \\
\bottomrule
\end{tabular*}
\tablenote{H$^*$ occupies its own site type ($^*_h$), a hydrogen reservoir; other adsorbates occupy step sites ($^*_s$). In the DFT calculations H$^*$ relaxes to the bridge between two step-edge atoms. R1--R4 are barrierless in the adsorption direction. Bold entries are the BEP-derived forward barriers. The table lists the DFT-derived energetics before thermodynamic adjustment (SI Section~S1).}
\end{table}

\subsection{Synthetic experiments}
\label{sec:experiments}

Each synthetic experiment pairs a reactor with the measurements that reactor can actually provide (\cref{tab:compat}). A packed-bed plug-flow reactor (PFR) gives the outlet gas composition; a series of runs at different catalyst loadings $W$ traces the conversion profile along the bed but provides no surface information. A Harrick-type diffuse-reflectance cell, modeled as a well-mixed flow reactor with a residence time of \pnDesignWashoutTau~s, records infrared (DRIFTS) bands of the adsorbates together with the outlet gas, during steady operation or after a feed or isotope switch. \Cref{tab:experiments} lists the experiments used here.

\begin{table}[!htbp]
\centering
\caption{Measurement access in the reactor configurations considered.}
\label{tab:compat}
\tableformat
\begin{tabularx}{\linewidth}{@{}lcccY@{}}
\toprule
Measurement & PFR & CSTR & Harrick cell & Sampling conditions \\
\midrule
Steady-state GC & \cmark & \cmark & (\cmark) & Vary loading in the PFR. Low conversion or bypassing can limit the cell signal. \\
Transient GC/MS & (\cmark) & \cmark & (\cmark) & Dispersion broadens the PFR transient. Ideal CSTR washout has $\tau=V/Q$. \\
Surface DRIFTS & \xmark & \xmark & \cmark & One optical spot samples the bed as conditions vary. \\
SSITKA by MS & \cmark & \cmark & \cmark & Outlet MS follows gas isotopologues after a feed switch. \\
Isotope DRIFTS + MS & \xmark & \xmark & \cmark & Infrared bands and outlet isotopologues can be recorded together. \\
Axial profiles & (\cmark) & n/a & \xmark & An axial capillary permits local gas sampling in a packed bed. \\
\bottomrule
\end{tabularx}
\tablenote{\cmark{} indicates an accessible measurement; a parenthesized check indicates a qualification in the last column; a dash indicates that the configuration lacks the required access. The packed bed has no optical window, and the internals of a Berty or recycle reactor obstruct the beam.}
\end{table}

\begin{table}[!htbp]
\centering
\caption{Synthetic experiments.}
\label{tab:experiments}
\tableformat
\begin{tabularx}{\linewidth}{@{}P{.25\linewidth}P{.15\linewidth}Y@{}}
\toprule
Experiment & Reactor & Measurements \\
\midrule
\multicolumn{3}{@{}l}{\emph{CO oxidation on Pt (equimolar CO/O$_2$ feed)}} \\
Gas, 500~K & PFR & Outlet CO, O$_2$, CO$_2$ at the inlet (0~g) and 9 loadings, 1--100~g \\
Gas, 450 and 550~K & PFR & As above; 9 loadings (1--100~g) at 450~K, 10 loadings (0.25--4~g) near the CO depletion front at 550~K \\
IR bands & Harrick cell & Steady CO$^*$ (and O$^*$) band amplitudes at 12 CO feed fractions, 0.01--0.50, at 450 and 500~K \\
Isotope switch, 500~K & Harrick cell & $^{12}$CO$\to^{13}$CO: absorbance at 18 wavenumbers, 10 times \\
\midrule
\multicolumn{3}{@{}l}{\emph{RWGS on Rh(211) (equimolar CO$_2$/H$_2$ feed)}} \\
Gas, 700--800~K & PFR & Outlet CO$_2$, H$_2$, CO and H$_2$O at 10 loadings, 0.1--20~g, at five temperatures \\
\midrule
\multicolumn{3}{@{}l}{\emph{CO isotope switch with slow exchange (\cref{sec:res_isotope})}} \\
GC, MS, IR & Harrick cell & Five GC samples, two MS channels every 4~s, 11 isotope-resolved spectra over 240~s \\
\bottomrule
\end{tabularx}
\tablenote{Gas readings carry Gaussian noise with standard deviation $\max(0.01|y|,10^{-4})$ in mole fraction; band amplitudes and absorbances carry 0.01 absorbance units. Sampling schedules, band shapes and the treatment of readings that fall below zero are given in SI Sections~S2--S3.}
\end{table}

The synthetic infrared response is linear in coverage, with fixed relative band intensities and no saturation or scattering corrections. Estimates of kinetic information therefore apply to a calibrated, linear detector at the stated noise level.

\subsection{Fitting and judging identifiability}
\label{sec:inverse}

Kinetic parameters are fitted by minimizing the noise-weighted misfit
\begin{equation}
    \chi^2(\pvec) = \sum_{i=1}^{N}
      \frac{\big[y_i-\hat y_i(\pvec)\big]^2}{\sigma_i^2},
    \label{eq:chi2}
\end{equation}
where $y_i$ is a synthetic reading, $\hat y_i(\pvec)$ the model prediction and $\sigma_i$ its noise standard deviation. The parameters $\pvec$ are the barriers $E_{a,j}$ and, where stated, the logarithmic prefactors $\ln A_j$. At one temperature the data fix only the combination $\ln k_j=\ln A_j-E_{a,j}/(k_BT)$. This is a structural limit, which no amount of data at that temperature removes; separating the barrier from the prefactor requires several temperatures. Where stated, a Gaussian penalty keeps each $\ln A_j$ near its transition-state-theory (Eyring) value; the CO-oxidation fits also carry a broad penalty, half an electronvolt wide, centred on each start's barriers (SI Section~S4). Each fit is started from several initial guesses; the spread across starts reflects the optimizer, not repeated experiments.

We judge identifiability in two complementary ways. The first is local. The Fisher information matrix $\mathbf{F}=\mathbf{J}^{\intercal}\cov^{-1}\mathbf{J}$, built from the sensitivities $\mathbf{J}=\partial\hat{\mathbf{y}}/\partial\pvec$ and the noise covariance $\cov$, measures how strongly the readings change, in units of noise, when the parameters change. Its eigenvectors are combinations of barriers, and its eigenvalues say how well each combination is determined~\cite{gutenkunst2007,Transtrum2015Sloppiness}; a combination with a near-zero eigenvalue can change without visibly changing the data. The same matrix compares candidate experiments: an experiment that adds more information about a barrier reduces its expected uncertainty~\cite{Franceschini2008Model-basedArt,yonge2024tap}.

The second check uses finite parameter changes. To profile a barrier (a fix-and-refit test), we fix it at a series of values and refit the other parameters at each value~\cite{raue2009}, which detects practical non-identifiability that the local analysis can miss~\cite{Wieland2021Identifiability}; for the CO-oxidation R3 profiles the prefactors are held at $k_BT/h$ and only the R2 barrier is refitted. If the misfit rises by more than 3.84 on both sides of the best fit, the two crossings bracket a nominal 95\% interval~\cite{Wilks1938LargeSample}. A profile that stays flat means the data do not determine that barrier over the scanned range, however small the uncertainty reported by a local approximation. Profiles therefore establish the reported intervals; the Fisher matrix guides where to look.

\subsection{Computational implementation and reproducibility}
\label{sec:implementation}

All synthetic data, fits, profiles and design calculations were computed with the open-source TCAT kinetics and inference tools. A public campaign repository contains the fixed inputs (generating parameters and the standardized noise draws, with checksums) and one executable notebook per result. Every number, table and figure in this paper and its Supporting Information is generated by those notebooks; SI Section~S6 maps each item to its notebook. Because every number is registered with a tolerance and checked when its notebook runs, a coding agent given only the paper and the repository can rebuild the notebooks and check each claim; an independent reproduction of this kind was carried out before release. The forward calculations were cross-checked against an independent solver, CIRCX~\cite{gusmao2026cspax,circx2026v010}. Software and data availability is given at the end of the paper.

\section{Results}
\label{sec:results}

\subsection{Steady-state gas composition determines the rate-controlling barrier}
\label{sec:res_gas}

\begin{figure}[!htbp]
    \centering
    \includegraphics[width=\linewidth]{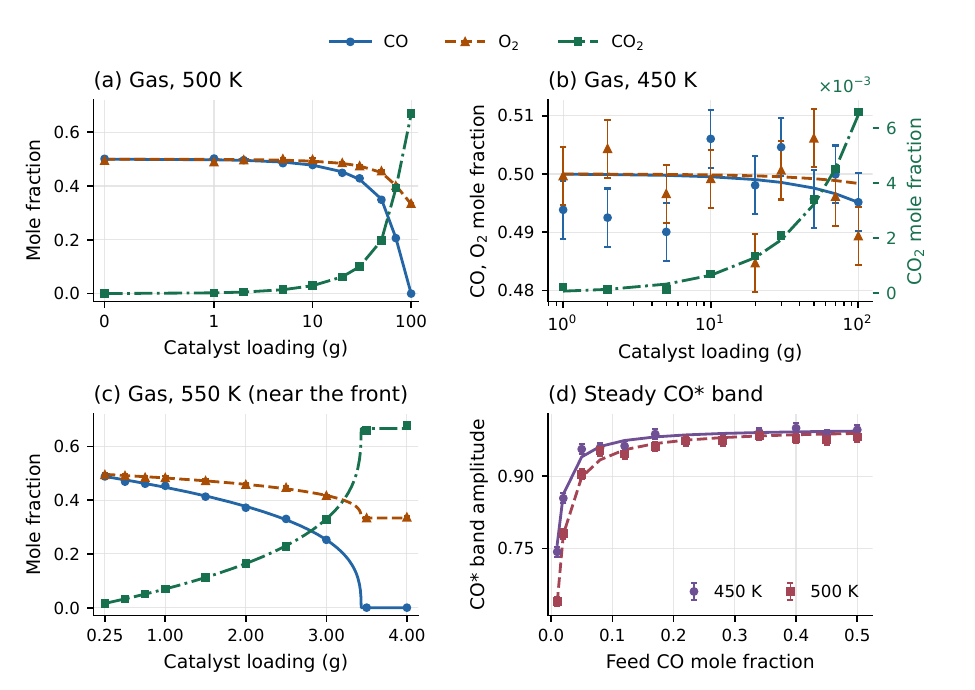}
    \caption{Synthetic CO-oxidation data. Lines show the noise-free predictions of the true mechanism; markers and error bars show the synthetic readings and one standard deviation. (a) Outlet gas at 500~K. (b) Outlet gas at 450~K, with CO$_2$ on the right axis. (c) Outlet gas at 550~K, with loadings concentrated near the CO depletion front. (d) Steady CO$^*$ band amplitude across CO feed fractions at 450 and 500~K.}
    \label{fig:synthetic_v2}
\end{figure}

\begin{figure}[!htbp]
\centering
\includegraphics[width=\linewidth]{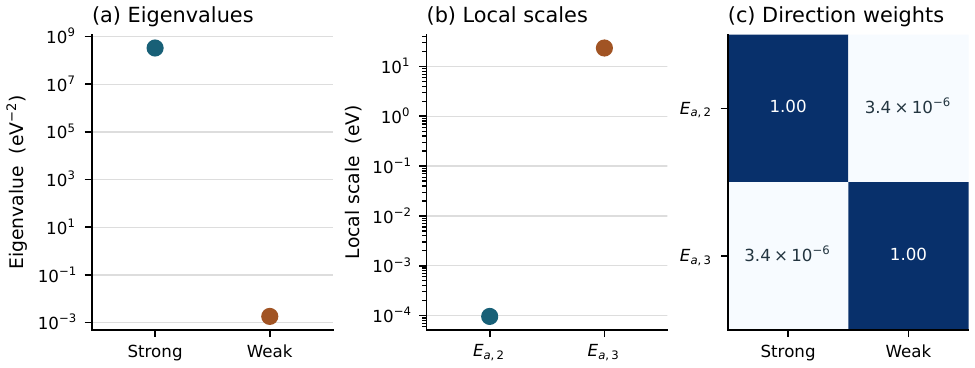}
\caption{Local information about the CO-oxidation barriers at the true kinetics, summed over the three gas experiments of \cref{tab:experiments} (500, 450 and 550~K) with the noise model given there. (a) Eigenvalues of the Fisher information matrix. (b) Local standard deviations from its inverse; the large value for R3 is not a measured uncertainty interval. (c) Composition of the eigenvectors: the well-determined direction is R2 and the poorly determined direction is R3.}\label{fig:identifiability}
\end{figure}

\Cref{fig:synthetic_v2} shows the synthetic CO-oxidation data. For the three gas experiments of \cref{tab:experiments}, the Fisher information about the two activated barriers spans about \pnFimSpanDecades{} orders of magnitude (\cref{fig:identifiability}). The well-determined direction is almost exactly the O$_2$ dissociation barrier (R2), with eigenvalue $\pnFimStrongMant\times10^{\pnFimStrongExp}$~eV$^{-2}$; the poorly determined direction is the surface-reaction barrier (R3), with eigenvalue $\pnFimWeakMant\times10^{\pnFimWeakExp}$~eV$^{-2}$. On a CO-covered surface the rate is controlled by the arrival of oxygen, so the gas data carry information about R2 and almost none about R3. The 500~K data supply \pnFimEOneStrongPct\% of the strong eigenvalue. Coverage readings taken at the same conditions as the gas data raise the weak eigenvalue by \pnFimCovWeakPct\% without changing its direction, which leaves it still about eleven orders of magnitude below the strong one.

\begin{figure}[!htbp]
    \centering
    \includegraphics[width=\linewidth]{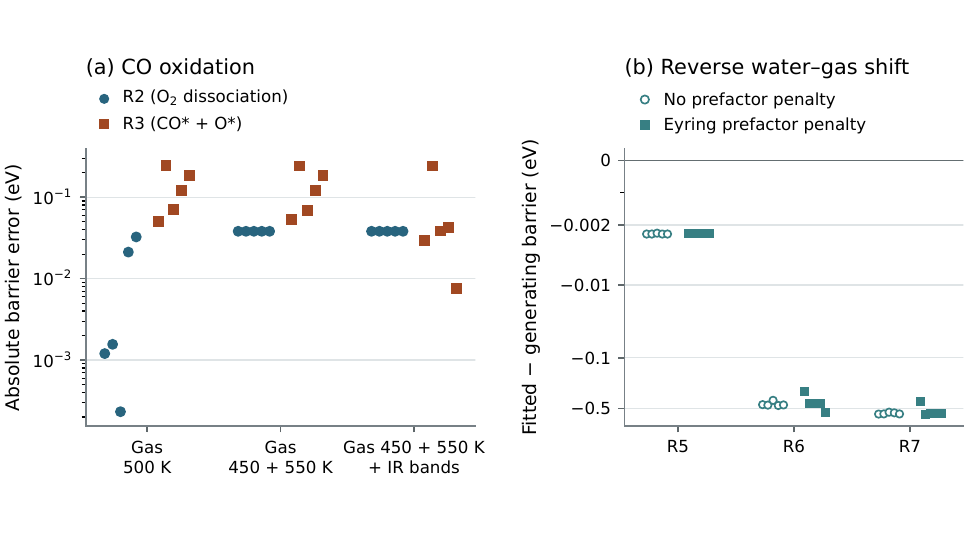}
    \caption{Barrier recovery. (a) Absolute CO-oxidation barrier errors for each optimizer start. (b) Signed RWGS barrier errors from the joint five-temperature fits; circles omit and squares include the prefactor penalty. The signed scale is linear within 0.0025~eV of zero and logarithmic beyond. Offsets distinguish starts.}
    \label{fig:progressive_v2}
\end{figure}

\begin{figure}[!htbp]
    \centering
    \includegraphics[width=\linewidth]{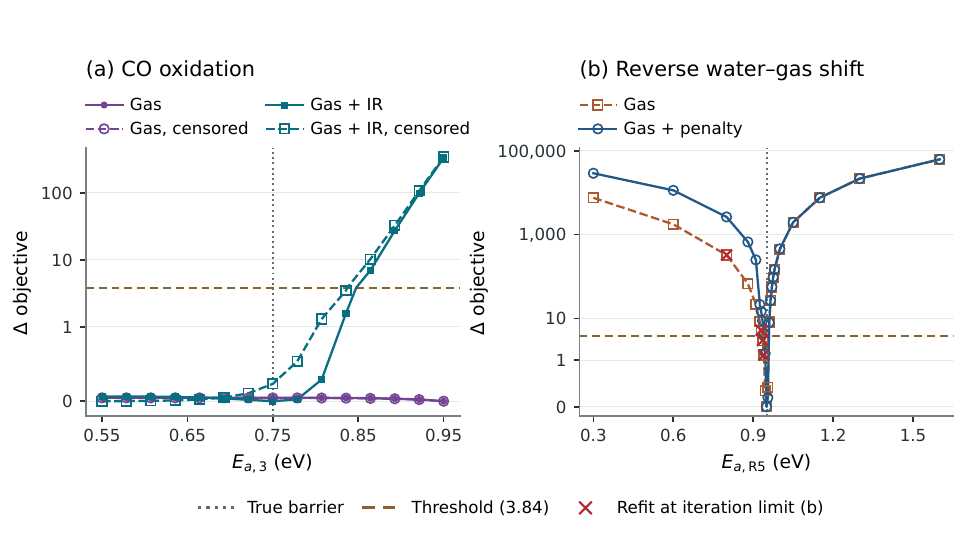}
\caption{Barrier profiles: the misfit after refitting the other parameters with one barrier held fixed, relative to its minimum (for R3, the R2 barrier is refitted with the prefactors fixed at $k_BT/h$). Dotted lines mark the true barriers; the horizontal line at 3.84 marks the nominal 95\% threshold. (a) CO-oxidation R3 from gas data at 450 and 550~K (circles) and with the IR bands added (squares); dashed lines treat readings reported as zero with the appropriate likelihood (SI Section~S3). (b) RWGS R5 from the five-temperature gas data with and without the prefactor penalty; crosses mark refits that reached their iteration limit.}
    \label{fig:profile_v2}
\end{figure}

The fits confirm this picture (\cref{tab:coox_v2,fig:progressive_v2}a). The profile of the R3 barrier is flat across the whole scan (\cref{fig:profile_v2}a), and the fits reach the same misfit from every start, each ending with R3 near its starting value: the gas data cannot tell these R3 values apart. The R2 barrier is recovered, but with a systematic offset. From gas data at 450 and 550~K the fitted R2 barrier is \pnCoFitEaTwoMultiT~eV, \pnCoFitEyringOffset~eV above the true value. The data were generated with the transition-state prefactor $k_BT/h$, whereas the fit assumes a temperature-independent prefactor. Fitting a constant prefactor to an elementary rate that follows $k_BT/h$ exactly between 450 and 550~K raises the apparent barrier by $k_{\rm B}\ln(550/450)/(1/450-1/550)=\pnCoFitEyringAnalytic$~eV; a fit to the noise-free readings returns this shift, and the noise in this one synthetic dataset moves the fit back by about 0.005~eV. This offset is a bias from the assumed model form, not a lack of information: the choice of prefactor model is part of the measurement of a barrier, at the level of a few hundredths of an eV.

\begin{table}[!htbp]
\centering
\caption{Barrier recovery from the CO-oxidation experiments.}
\label{tab:coox_v2}
\tableformat
\begin{tabularx}{\linewidth}{@{}Ycccc@{}}
\toprule
Data fitted & Fits & $|\Delta E_{a,2}|$ (eV) & $|\Delta E_{a,3}|$ (eV) & $\chi^2/N$ \\
\midrule
Gas, 500~K & \pnCoFitLOneReturned/5 & $\pnCoFitLOneDEaTwo\pm\pnCoFitLOneDEaTwoSD$ & $\pnCoFitLOneDEaThree\pm\pnCoFitLOneDEaThreeSD$ & \pnCoFitLOneChi \\
Gas, 450 and 550~K & \pnCoFitLThreeReturned/5 & $\pnCoFitLThreeDEaTwo\pm\pnCoFitLThreeDEaTwoSD$ & $\pnCoFitLThreeDEaThree\pm\pnCoFitLThreeDEaThreeSD$ & \pnCoFitLThreeChi \\
Gas, 450 and 550~K + IR bands & \pnCoFitLFourReturned/5 & $\pnCoFitLFourDEaTwo\pm\pnCoFitLFourDEaTwoSD$ & $\pnCoFitLFourDEaThree\pm\pnCoFitLFourDEaThreeSD$ & \pnCoFitLFourChi \\
\bottomrule
\end{tabularx}
\tablenote{Errors are the mean and standard deviation of the absolute barrier error over five optimizer starts on one synthetic dataset; the spread reflects the optimizer, not a measurement uncertainty; the R3 starts are spread around the true value. Every fit ended on the optimizer's step-size test rather than its gradient test, so along the weakly determined R3 direction the stopping point, and hence $|\Delta E_{a,3}|$, depends on numerical details and changes between computers by several hundredths of an eV; the R2 errors and $\chi^2/N$ do not. $\chi^2/N$ is the misfit per reading, excluding the prefactor penalty.}
\end{table}

RWGS shows the same pattern with a larger network (\cref{tab:rwgs_v2,fig:progressive_v2}b). Fitting the gas data from all five temperatures jointly for both the barrier and the prefactor of R5--R7, the CO$_2^*$ dissociation barrier (R5) is recovered to within 0.003~eV in every fit, with or without a penalty on the prefactors. The water and hydroxyl dissociation barriers (R6, R7) are not bounded: they end 0.3--0.6~eV below their true values, near the edge of the $\pm$\pnRwgsFitBoxEa~eV search range, at the same misfit from every start. The data do not stop these barriers before the search bounds do, so their errors measure the search range rather than the data. The prefactor penalty holds $\ln A_6$ and $\ln A_7$ at their Eyring values but does not move the barriers: a prefactor close to its expected value can accompany a barrier that is wrong by half an electronvolt. Without the penalty, $\ln A_6$ runs to the edge of its search range.

\begin{table}[!htbp]
\centering
\caption{Joint barrier and prefactor fits for R5--R7 from the RWGS gas data.}
\label{tab:rwgs_v2}
\tableformat
\begin{tabular*}{\linewidth}{@{\extracolsep{\fill}}lcccc@{}}
\toprule
& \multicolumn{2}{c}{With prefactor penalty} &
\multicolumn{2}{c}{Without prefactor penalty} \\
\cmidrule(lr){2-3}\cmidrule(lr){4-5}
Step & $\Delta E_a$ (eV) & $|\Delta\ln A|_{\max}$ &
$\Delta E_a$ (eV) & $|\Delta\ln A|_{\max}$ \\
\midrule
R5 (CO$_2^*$ diss.) & $\pnRwgsFitRFiveDEaPrior \pm \pnRwgsFitRFiveSDPrior$ & \pnRwgsFitRFiveDlnAPrior &
$\pnRwgsFitRFiveDEaFree \pm \pnRwgsFitRFiveSDFree$ & \pnRwgsFitRFiveDlnAFree \\
R6 (H$_2$O$^*$ diss.) & $\pnRwgsFitRSixDEaPrior \pm \pnRwgsFitRSixSDPrior$ & $\pnRwgsFitRSixDlnAPrior$ &
$\pnRwgsFitRSixDEaFree \pm \pnRwgsFitRSixSDFree$ & \pnRwgsFitRSixDlnAFree \\
R7 (OH$^*$ diss.) & $\pnRwgsFitRSevenDEaPrior \pm \pnRwgsFitRSevenSDPrior$ & $\pnRwgsFitRSevenDlnAPrior$ &
$\pnRwgsFitRSevenDEaFree \pm \pnRwgsFitRSevenSDFree$ & \pnRwgsFitRSevenDlnAFree \\
\bottomrule
\end{tabular*}
\tablenote{Signed barrier errors (mean $\pm$ standard deviation over five optimizer starts on one synthetic dataset; the spread reflects the optimizer, not a measurement uncertainty) and the largest prefactor departure. Search bounds: $\ln A$ within \pnRwgsFitBoxLnA{} and $E_a$ within \pnRwgsFitBoxEa~eV of the true values. True barriers: (\pnRwgsFitEaFiveTrue, \pnRwgsFitEaSixTrue, \pnRwgsFitEaSevenTrue)~eV; true $\ln A=\pnRwgsFitLnATrue$, the Eyring value at 750~K~\cite{Chorkendorff2007ConceptsModern}.}
\end{table}

A good fit and a recovered parameter are therefore different things, and the profiles show which barriers the data actually bound (\cref{fig:profile_v2}). For R5, the 95\% interval is \pnRwgsLoPenalty--\pnRwgsHiPenalty~eV with the prefactor penalty and \pnRwgsLoFree--\pnRwgsHiFree~eV without it, and both contain the true value. Both upper limits and the lower limit with the penalty lie between refits that converged. Without the penalty, the refits nearest the lower limit were still improving slowly when they reached their iteration limit. Such a refit can only overestimate the misfit, so this limit still lies between \pnRwgsLoFreeBracketLo\ and \pnRwgsLoFreeBracketHi~eV. (The profiles use a separate noise realization of the same experiment from the fits in \cref{tab:rwgs_v2}.) The upper limits coincide because the data alone set them; the penalty matters only on the low side, where without it the prefactors of other steps can compensate for a lower R5 barrier. For the CO-oxidation R3 barrier, the profile of the gas-only fit is flat across the whole 0.55--0.95~eV scan: gas composition does not bound R3 at all.

\subsection{Where to sample: catalyst loading near the depletion front}
\label{sec:res_front}

At 550~K the CO in an equimolar feed is consumed within the first few grams of catalyst (\cref{fig:synthetic_v2}c). A conventional design with loadings spread logarithmically over 1--100~g mostly samples the fully converted bed, where the outlet no longer changes with the kinetics. To compare designs at equal sample count, we removed each of the ten front-focused loadings in turn and compared the remaining nine with nine conventional loadings. Holding R3 fixed, the front-focused designs carry \pnDesignFrontDiagLawMin--\pnDesignFrontDiagLawMax{} times more information about R2 when the noise is proportional to the signal, and \pnDesignFrontDiagCommonMin--\pnDesignFrontDiagCommonMax{} times more when every reading has the same noise. When R3 is fitted at the same time, the advantage grows to about \pnDesignFrontProjLawMin-fold or more: across the converted bed the effects of R2 and R3 on the outlet are hard to separate, whereas near the front they differ. A coarse preliminary scan is enough to locate the front before the loadings are chosen.

\subsection{Surface infrared bands help where coverage still responds}
\label{sec:res_ir}

\begin{figure}[!htbp]
    \centering
    \includegraphics[width=\linewidth]{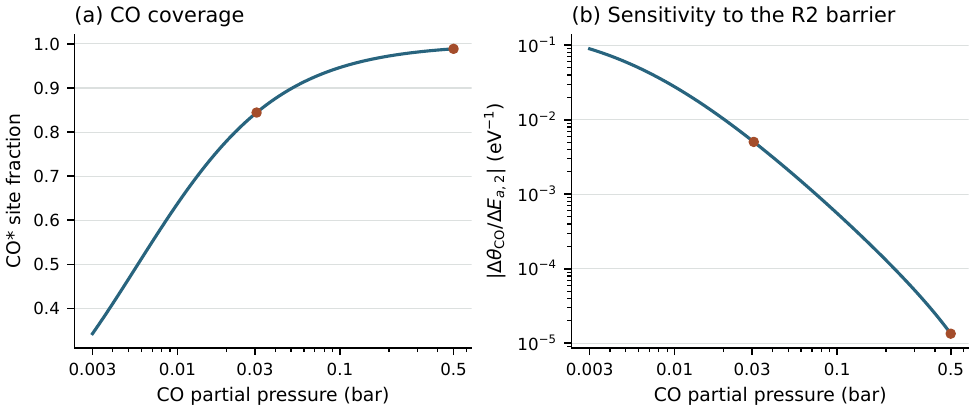}
    \caption{CO oxidation at fixed gas composition, 500~K and 1~bar. (a) CO coverage as a function of CO partial pressure. (b) Change in CO coverage per eV change in the O$_2$ dissociation barrier. Circles mark the two pressures compared in the text.}\label{fig:crossover}
\end{figure}

Under steady operation, surface coverages are set by the local gas composition and the kinetics. At the conditions of the gas experiments the Pt surface is nearly saturated with CO, so the CO band barely responds to the kinetics: adding steady-state DRIFTS at those conditions leaves the poorly determined direction of \cref{fig:identifiability} unchanged and raises its eigenvalue by only \pnFimCovWeakPct\%. The coverage responds to the kinetics much more at lower CO pressure, as \cref{fig:crossover} shows for the O$_2$ dissociation barrier. At 500~K the CO coverage falls from \pnFimCrossThetaRich{} at a CO partial pressure of 0.5~bar to \pnFimCrossThetaLean{} at \pnFimCrossPLean~bar, and its sensitivity to the R2 barrier is largest at the lowest pressure sampled, \pnFimCrossPMaxSens~bar.

Measuring the bands across CO feed fractions from 0.01 to 0.50 therefore adds information that the gas data lack, including about the surface reaction. With these bands added to the two-temperature gas data, the R3 profile rises through the 95\% threshold at \pnCoUpperSquared~eV (\cref{fig:profile_v2}a), giving an upper limit on the surface-reaction barrier where the gas data gave none. No lower limit appears within the scan. This limit holds only because the R3 prefactor is fixed at its transition-state value: the bands constrain the R3 rate constant near 450--500~K rather than the barrier itself, so if $\ln A_3$ is also fitted the limit moves to higher barriers or is lost within the scan, depending on how tightly the prefactor is constrained. What the bands add is information about the surface-reaction rate; turning it into a barrier requires an independent estimate of the prefactor. Part of the low-coverage band readings fall below zero once noise is added and are reported as zero; treating these readings with the appropriate likelihood moves the upper limit by about 0.01~eV (SI Section~S3).

\subsection{Isotope switches: when does the label carry kinetic information?}
\label{sec:res_isotope}

At steady state a reversible step can carry isotope label in both directions even when its net rate is small, so an isotope switch can in principle measure exchange rates that steady gas data cannot. Whether it does depends on the size of the labeled surface pool and how fast it exchanges with the gas, compared with gas washout and the sampling times.

The CO-oxidation mechanism of \cref{tab:coox_mechanism} shows the unfavorable case. Its CO binding is weak (desorption barrier \pnMechCoEarOne~eV), so in the model adsorbed CO exchanges with the gas extremely fast. In a $^{12}$CO$\to^{13}$CO switch at 500~K in the Harrick cell, the surface is \pnEEightThetaCO\% covered by CO, yet the surface holds only \pnEEightInventoryPct\% as much CO as the gas in the cell, and each adsorbed CO desorbs within tens of picoseconds. The surface label therefore follows the gas label, which follows ordinary washout with the \pnDesignWashoutTau~s residence time. Over all 180 synthetic absorbance readings, the predicted spectra differ from those of pure washout by at most \pnEEightWashoutSigma{} noise standard deviations. The switch measures the residence time of the cell, not the kinetics: rate sets whose forward R3 rate constants differ by more than two orders of magnitude predict surface label fractions that agree to within $2\times10^{-5}$ at the acquisition times (SI Section~S5). Real Pt binds CO far more strongly than this model, but binding weakens on a CO-saturated surface, and the measured $^{13}$CO/$^{12}$CO exchange on saturated Pt clusters~\cite{Allian2011COPt} extrapolates to surface residence times of tens of milliseconds at 500~K, still more than two orders of magnitude shorter than washout. The conclusion therefore holds for realistic CO kinetics; it would fail only if adsorbed CO lived for seconds, as it would if the low-coverage binding energy applied to the saturated layer.

RWGS on Rh shows a related limit set by turnover times. For a stoichiometric feed at 700~K and 0.5~g, the O$^*$ and OH$^*$ pools turn over in \pnDesignTauOStarSevenHundred{} and \pnDesignTauOHStarSevenHundred~\si{\micro\second}, far shorter than any practical spectroscopic acquisition. Lowering the temperature slows turnover and brings R7 closer to equilibrium, but also shrinks the gas signal (\cref{tab:timescale_ladder}). Between 800 and 650~K the ratio of gross to net flux through R7 drops from \pnDesignLadderEightHundredRSeven{} to \pnDesignLadderSixFiftyRSeven{}, while the outlet CO fraction at 0.5~g drops from \pnDesignLadderEightHundredXCO{} to \pnDesignLadderSixFiftyXCO; at 600~K the GC signal-to-noise ratio is only \pnDesignLadderSixHundredSN. A fast step can still affect a slower measured response through its coupling to other steps, but turnover time alone sets no minimum detector frequency: what matters is whether rate sets that fit the gas data predict distinguishable readings at the actual acquisition times.

\begin{table}[!htbp]
\centering
\caption{RWGS turnover and outlet CO at $W=0.5$~g.}
\label{tab:timescale_ladder}
\tableformat
\begin{tabular*}{\linewidth}{@{\extracolsep{\fill}}lcccc@{}}
\toprule
$T$ (K) & R7 gross/net & $1/|\mathrm{TOF}|$ (s) & $x_{\mathrm{CO}}$ & S/N (GC) \\
\midrule
800 & \pnDesignLadderEightHundredRSeven & \pnDesignLadderEightHundredTof & \pnDesignLadderEightHundredXCO & \pnDesignLadderEightHundredSN \\
750 & \pnDesignLadderSevenFiftyRSeven & \pnDesignLadderSevenFiftyTof & \pnDesignLadderSevenFiftyXCO & \pnDesignLadderSevenFiftySN \\
700 & \pnDesignLadderSevenHundredRSeven & \pnDesignLadderSevenHundredTof & \pnDesignLadderSevenHundredXCO & \pnDesignLadderSevenHundredSN \\
650 & \pnDesignLadderSixFiftyRSeven & \pnDesignLadderSixFiftyTof & \pnDesignLadderSixFiftyXCO & \pnDesignLadderSixFiftySN \\
625 & \pnDesignLadderSixTwentyFiveRSeven & \pnDesignLadderSixTwentyFiveTof & \pnDesignLadderSixTwentyFiveXCO & \pnDesignLadderSixTwentyFiveSN \\
600 & \pnDesignLadderSixHundredRSeven & \pnDesignLadderSixHundredTof & \pnDesignLadderSixHundredXCO & \pnDesignLadderSixHundredSN \\
\bottomrule
\end{tabular*}
\tablenote{True kinetics, equal step and hydrogen site inventories and a stoichiometric feed. R7 gross/net is the larger directional flux divided by the net turnover.}
\end{table}

The favorable case is a constructed CO system in which the labeled surface pool is large and exchanges slowly; it is chosen to show what a switch can recover when that condition holds, not to model a specific catalyst. We simulated a $^{12}$CO$\to^{13}$CO switch at 500~K in the Harrick cell for CO oxidation with an elementary desorption rate constant $k_{\mathrm{des}}=0.015$~s$^{-1}$, a CO conversion of 0.20 and a CO$^*$ site fraction of 0.65, so that the surface label lags the gas by tens of seconds. Gas chromatography, mass spectrometry and isotope-resolved DRIFTS each sampled the switch on their own schedule (\cref{tab:experiments}), with each reading averaged over its exposure and shifted by the transport delay; an inert-tracer switch and a reference spectrum calibrated the residence time, MS delay and absorbance scale (SI Section~S5). At fixed conversion, the GC readings are identical for every value of $k_{\mathrm{des}}$, so GC alone leaves the rate undetermined; this is a structural limit, not a matter of noise. Labeled adsorption and the reverse surface reaction feed the $^{13}$CO$^*$ pool, while desorption and the forward reaction drain it. The outlet MS channels therefore respond to how fast labeled carbon exchanges with the gas, and the optical bands respond to how much of it is on the surface.

\begin{figure}[!htbp]
\centering
\includegraphics[width=\linewidth]{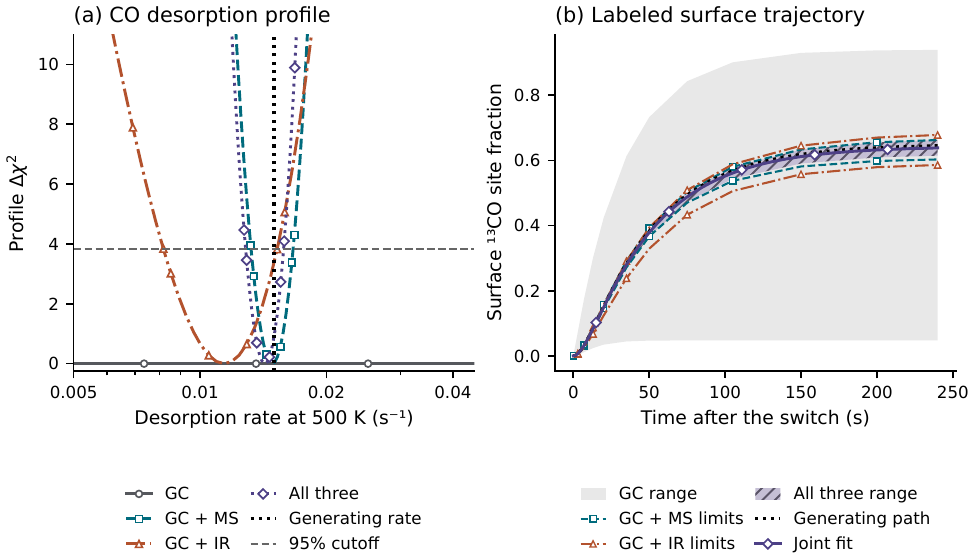}
\caption{Rate and surface-trajectory uncertainty after the isotope switch. (a) Profiles of the CO desorption rate constant for each instrument combination. (b) Range of labeled surface coverage consistent with the data at 12 times; lines join pointwise limits and are not simultaneous confidence bands. The true trajectory and the joint fit are shown for comparison.}
\label{fig:harrick_switch}
\end{figure}

\Cref{tab:harrick_switch} and \cref{fig:harrick_switch} show what each combination of instruments recovers from one noisy realization. GC alone gives a flat profile and leaves the labeled surface coverage anywhere between \pnHarrickPathGcLo{} and \pnHarrickPathGcHi{} of the sites 35~s after the switch. Adding either the MS channels or the IR bands bounds the rate on both sides, and each interval contains the true value; with all three instruments the 95\% interval is \pnHarrickProfAllLo--\pnHarrickProfAllHi~s$^{-1}$, and the fitted surface trajectory follows the true one with a root-mean-square deviation of \pnHarrickTrajRmse{} in site fraction.

\begin{table}[!htbp]
\centering
\caption{CO desorption rate constant and labeled surface coverage from one synthetic isotope switch.}
\label{tab:harrick_switch}
\tableformat
\begin{tabular*}{\linewidth}{@{\extracolsep{\fill}}lccc@{}}
\toprule
Signals & Fitted $k_{\mathrm{des}}$ (s$^{-1}$) & 95\% interval (s$^{-1}$) & $^{13}$CO$^*$ at 35~s \\
\midrule
GC & --- & unbounded & \pnHarrickPathGcLo--\pnHarrickPathGcHi \\
GC + MS & \pnHarrickKMs & \pnHarrickProfMsLo--\pnHarrickProfMsHi & \pnHarrickPathMsLo--\pnHarrickPathMsHi \\
GC + IR & \pnHarrickKIr & \pnHarrickProfIrLo--\pnHarrickProfIrHi & \pnHarrickPathIrLo--\pnHarrickPathIrHi \\
All three & \pnHarrickKAll & \pnHarrickProfAllLo--\pnHarrickProfAllHi & \pnHarrickPathAllLo--\pnHarrickPathAllHi \\
\bottomrule
\end{tabular*}
\tablenote{True $k_{\mathrm{des}}=0.0150$~s$^{-1}$. Intervals are from profiles. The last column gives the range of $^{13}$CO$^*$ site fractions consistent with the data 35~s after the switch (true value \pnHarrickPathTruth). IR denotes isotope-resolved DRIFTS.}
\end{table}

\begin{figure}[!htbp]
\centering
\includegraphics[width=\linewidth]{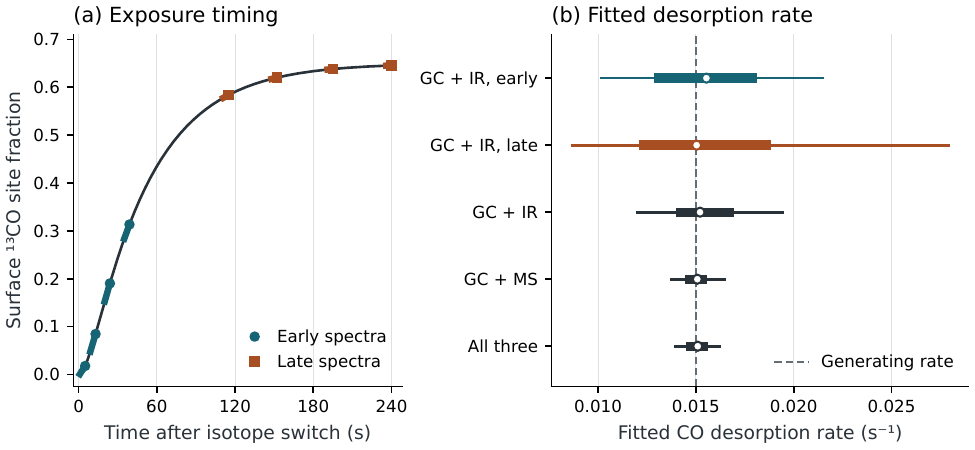}
\caption{Acquisition timing and recovery of the CO desorption rate constant. (a) True $^{13}$CO$^*$ coverage; thick segments span each 4~s optical exposure for the early (circles) and late (squares) schedules, which share one pre-switch spectrum. (b) Fitted rate constants across 256 noise realizations for each design: circles mark medians, thick lines the 25th--75th and thin lines the 5th--95th percentiles.}
\label{fig:harrick_sampling_design}
\end{figure}

When the spectra are taken matters as much as which instrument is used. Keeping GC and one pre-switch spectrum, we placed four further spectra either on the rise of the surface label (5, 13, 24 and 39~s) or near the plateau (115, 152, 195 and 240~s) and repeated the fit for 256 independent noise realizations (\cref{fig:harrick_sampling_design}). Sampling the rise reduced the root-mean-square error in $k_{\mathrm{des}}$ by \pnHarrickRmseReduction\%, from \pnHarrickRmseLate{} to \pnHarrickRmseEarly~s$^{-1}$; a second set of 256 realizations gave \pnHarrickRmseReductionSetTwo\%. With full schedules, the error was \pnHarrickRmseIr~s$^{-1}$ for GC with IR, \pnHarrickRmseMs~s$^{-1}$ for GC with MS and \pnHarrickRmseAll~s$^{-1}$ with all three. The repeated realizations also test the intervals themselves: the nominal 95\% interval from all three instruments contained the true rate in \pnHarrickCovBoth{} of 512 experiments (\pnHarrickCovBothPct\%), so the stated confidence level holds in this system.

\section{Checklist for designing and interpreting kinetic experiments}
\label{sec:guidance}

\Cref{tab:reassembly} summarizes, for each type of measurement, what it determined in the two mechanisms, what to do and what not to trust. The rules below expand on it.

\begin{table}[!htbp]
\centering
\caption{Checklist: what each measurement determined, what to do and what not to trust.}
\label{tab:reassembly}
\tableformat
\begin{tabularx}{\linewidth}{@{}P{.15\linewidth}YYY@{}}
\toprule
Measurement & What it determined here & Do this & Don't trust \\
\midrule
Steady gas composition & The rate-controlling barrier: CO-oxidation O$_2$ dissociation; RWGS CO$_2^*$ dissociation within 0.003~eV. Not the CO-oxidation surface reaction, nor the RWGS water and hydroxyl dissociation barriers & Fit several temperatures with a prefactor model consistent with the kinetics; refit with each reported barrier held fixed & Barriers of non-controlling steps, however good the fit; barriers that end at a search bound or at their starting value; the prefactor model is itself worth \pnCoFitEyringOffset~eV here \\
Catalyst loading & \pnDesignFrontDiagLawMin--\pnDesignFrontDiagLawMax$\times$ more information on the O$_2$ dissociation barrier with loadings near the CO depletion front & Locate the front with a coarse scan, then concentrate loadings there & Samples from a fully converted bed; an isothermal model where the front releases heat \\
Surface IR bands & The surface-reaction rate constant, from bands across CO feed fractions; an upper limit on its barrier only with the prefactor fixed & Measure where the coverage is not saturated (CO-lean feeds) & Bands on a CO-saturated surface; band readings clipped at zero \\
Isotope switch & CO oxidation: label follows washout, no kinetic information. Constructed slow pool: desorption rate recovered; sampling the rise cut its error by \pnHarrickRmseReduction--\pnHarrickRmseReductionSetTwo\%. RWGS: O$^*$, OH$^*$ turn over in microseconds & Compare surface pool with gas holdup and surface residence time with washout before running; calibrate washout and delays with an inert tracer; sample the rise of the label & Spectra of a fast-exchanging pool, which report the cell residence time; GC alone at fixed conversion \\
\bottomrule
\end{tabularx}
\end{table}

\paragraph{Expect steady gas data to determine only the rate-controlling barrier.} In both mechanisms, gas composition determined the barrier of the step that controls the rate and left the others free, even when the fit was excellent. Before reporting a barrier, check that the data bound it: refit with that barrier held at several fixed values and see whether the misfit rises. A barrier whose value stays where the optimizer started is not a measurement.

\paragraph{Fit over several temperatures with a prefactor model consistent with the kinetics.} At a single temperature only the rate constant is determined. Across temperatures, the assumed temperature dependence of the prefactor enters the fitted barrier; a constant prefactor applied to transition-state kinetics shifted it by \pnCoFitEyringOffset~eV here. Penalties that hold prefactors near expected values can make the fit look well behaved while the barriers of non-controlling steps remain wrong by tenths of an eV, so the prefactor treatment should be reported with the barriers.

\paragraph{Put measurements where the response changes.} Near the CO depletion front the outlet composition changes rapidly with the kinetics; in a fully converted bed it does not. A preliminary scan to locate the front, followed by loadings concentrated there, gave several times more information at the same number of runs.

\paragraph{Take surface spectra where the coverage is not saturated.} DRIFTS on a CO-poisoned surface adds little to the gas data. Spectra across feed compositions, extending to CO-lean conditions, constrained the surface-reaction rate, which the gas data could not bound at all; with the prefactor fixed at its transition-state value, this gave an upper limit on the barrier.

\paragraph{Check the labeled pool before running an isotope switch.} In SSITKA terms, compare the surface pool with the gas holdup of the cell, and the surface residence time of the label with the cell residence time and the sampling interval. If surface exchange is much faster than washout, the spectra report the residence time of the cell. If the pool is large and exchanges slowly, place the spectra on the rise of the label rather than on the plateau, and account for exposure time and transport delay in the model.

\paragraph{Calibrate separately.} For a response proportional to $cA\exp[-E_a/(k_BT)]$, a constant detector gain $c$ is absorbed into the fitted prefactor (a structural limit), but by the same algebra a gain that drifts with temperature changes the apparent barrier. In the isotope switch, an inert-tracer switch fixed the residence time and MS delay and a reference spectrum fixed the absorbance scale, so that the kinetic fit did not have to determine them.

These conclusions come from two synthetic mechanisms with a known model form, Gaussian measurement noise, linear detector responses and isothermal, transport-free reactors. Near the depletion front a real bed also releases the most heat, so the loading rule should be applied together with the usual checks for isothermality and transport limits. Real experiments add model-form error, drifting calibrations and correlated noise, all of which further reduce what the data determine. The benchmark shows which barriers can be recovered under favorable conditions; a barrier that cannot be recovered here is unlikely to be recovered from comparable real data.

\section{Conclusions}
\label{sec:conclusions}

Synthetic experiments with known kinetics show directly which barriers a measurement determines. Steady-state gas composition pins down the rate-controlling barrier and leaves the others free, even when the fit is excellent. Choosing conditions where the response changes adds information about the remaining steps, although in these benchmarks it bounded them only partly: loadings near the depletion front sharpen the rate-controlling barrier, surface spectra where the coverage is not saturated constrained the surface-reaction rate (and, with a fixed prefactor, gave an upper limit on its barrier), and isotope switches recover exchange rates only on surface pools that hold the label long enough to be sampled during its rise. We recommend profiling the fit for every reported barrier and stating the prefactor model used to obtain it, since this distinguishes barriers that are determined by the data from those that are simply returned by the fitting procedure. A barrier that cannot be recovered from synthetic data with a known model is unlikely to be recovered from comparable real data.

\section*{Software and data availability}
\label{app:software}

The reproduction campaign, including the fixed inputs with checksums, the final structures and trajectories of the 46 DFT calculations behind the RWGS energies, the pipeline scripts and one notebook per result, is available at \url{https://github.com/TransientCatalysis/tcat-campaign-identifiability} (release v1.0.0~\cite{tcatcampaignident2026v100}). Its \texttt{toolchain.txt} pins every package it uses. The forward models, including the two-site RWGS rates, are built on tcat-kinetics v0.3.0~\cite{tcatkinetics2026v030}. The notebooks follow tcat-campaign-standard v0.5.0~\cite{tcatcampaign2026v050}, which builds on the TCAT data and tool standards~\cite{tcatdata2026v0140,tcattool2026v070}; all are MIT-licensed and available from \url{https://github.com/TransientCatalysis}. The forward cross-checks used CIRCX v0.1.0~\cite{circx2026v010} (\url{https://github.com/gusmaogabriels/circx}), whose release includes the reference outputs the campaign compares against.

\begin{acknowledgement}
N.-K.Y. acknowledges funding from the U.S. Department of Energy, Office of Science, Office of Basic Energy Sciences, Chemical Sciences, Geosciences, and Biosciences Division under Award Number DE-SC0016486. G.S.G. and A.J.M. acknowledge support from the U.S. Department of Energy, Office of Science, through the Genesis Mission under Award Number DE-SC0026638. We thank Solomon Oyakhire for independently reproducing the results from the paper and its repository, and Michael Janik, Robert Rioux and John Kitchin for their help and many helpful discussions. Claude (Anthropic) was used to draft and edit the manuscript text, to write and run the notebooks, pipeline and figure scripts of the reproduction campaign, which regenerate the synthetic data and refit the models, to check the DFT records and to check the references. The authors reviewed all results and changes and take full responsibility for the content of this work.
\end{acknowledgement}

\begin{suppinfo}
Mechanism energetics and thermodynamic adjustment; forward reactor and observation models; noise models and readings below zero; stoichiometric analysis; isotope-switch details; map of results to reproduction notebooks (PDF).
\end{suppinfo}

\bibliography{references,references2}

\clearpage


\section*{Supplementary material}

# Supporting Information:
# Supporting Information: Parameter identifiability in inverse microkinetic modeling: a synthetic multimodal benchmark


Gabriel S. Gusmão, Neung-Kyung Yu, and Andrew J. Medford*

*School of Chemical & Biomolecular Engineering, Georgia Institute of Technology, Atlanta, GA 30332, United States*

E-mail: ajm@gatech.edu


Every number, table and figure in this document is generated by the reproduction notebooks listed in section S6. The notebooks contain the derivations and numerical checks summarized here in fuller form.

## S1 Mechanism energetics

**CO oxidation.** The three-step energetics follow the CO-oxidation example distributed with CatMAP,[S1] whose adsorption energies are taken from Falsig *et al.*[S2] Transition-state energies follow from the linear scaling fitted to that example, and gas free energies at 500 K from NIST Shomate parameters.[S3] The resulting $O^*$ and $CO^*$ coordinates are 1.62 and 1.70 eV. The rounded barriers in Table 1 define the benchmark.

**RWGS.** The RWGS reaction energies come from spin-polarized PBE calculations on (211) surfaces of six metals (table S2), carried out by G.S.G. in 2020–2021 for his dissertation, which describes the slab model and shows the Rh(211) RWGS energy diagram.[S4] For each adsorbate and metal, starting geometries were generated over the symmetry-distinct adsorption sites and, for molecules, over which atom faces the surface; each was relaxed with Quantum ESPRESSO through ASE, and the lowest final total energy among the sampled configurations was kept. A starting geometry that was not sampled could relax to a lower energy. The calculations used the PBE functional with spin polarization and a dipole correction, a 500 eV plane-wave cutoff (5000 eV for the density), $4 \times 4 \times 1$ $k$-points and Gaussian smearing of 0.05 eV, with relaxation to residual forces below $0.03\,\mathrm{eV\,Å^{-1}}$, on $3 \times 3$ four-layer (211) slabs (36 metal atoms, the bottom two layers fixed) with nominally 10 Å of vacuum on each side. Adsorbates were tethered to the surface by ASE Hookean restraints that act only beyond 4 Å; none is stretched in any Rh structure, and every final force, restraint forces included, is below $0.03\,\mathrm{eV\,Å^{-1}}$. The 46 selected final structures, their full relaxation trajectories, the calculator settings and the total energies are distributed with the reproduction campaign (`frozen/dft_211/`, CC BY 4.0). For Rh, which supplies every energy in the mechanism, they reproduce the archived values exactly. For the other five metals, 52 of 55 agree exactly; the three that differ by at most 5 meV (Cu $O^*$, Cu $H^*$, Au $OH^*$) come from other site runs in the same calculation sets. For Rh, a least-squares fit of the formation energies to the $C^*$ and $O^*$ descriptors gives $E_{C^*} = -2.664678$ eV and $E_{O^*} = 1.090237$ eV in a reference in which $CO_2(g)$, $CO(g)$, $H_2(g)$ and the vacant sites have zero formation energy. Barriers follow from the transition-state scaling relations in table S1. The benchmark uses only Rh, but the same calculations give the full set of reaction energies, barriers and descriptor coordinates for Cu, Pd, Pt, Ag and Au (table S2). The synthetic data generation can therefore be extended to these metals without new calculations, provided the thermodynamic adjustment is repeated for each; the campaign provides this set as a single input file. Figure S1 shows one sequence of steps through the network.

Table S1: Scaling relations for transition-state energies, $\Delta e_{\mathrm{TS}} = \alpha\,\Delta e_r + \beta$.

| Bond type | $\alpha$ | $\beta$ (eV) | Source |
|---|---|---|---|
| Hydrogenation | 0.69 | 0.73 | Ulissi *et al.*[S5] |
| Other (non-hydrogenation) | 0.73 | 1.04 | Ulissi *et al.*[S5] |
| O–H | 0.65 | 1.02 | Data credited to Wang *et al.*[S6] |
| HO–H | 0.59 | 1.02 | Data credited to Wang *et al.*[S6] |
| H–H | 0.54 | 0.60 | Table 2 of Wang *et al.*[S7] |
| CO–O | 0.26 | 1.13 | Medford *et al.*[S8] |
| CO–OH | 0.01 | 0.81 | Yoo *et al.*[S9] |
| O–O | 0.55 | 1.03 | Wang *et al.*[S6] (catalogue), Falsig *et al.*[S10] (fit data) |

In Table 2.1 of Gusmão's dissertation[S4] (pp. 21–22), the footnote on conversion to BEP form accompanies Wang *et al.*[S6] (dissertation ref. 67). The original coefficient catalogue assigns that reference to O–H, HO–H and O–O. Unweighted fits of activation energy to reaction energy reproduce the three pairs from archived Catalysis-Hub (211) records.[S11] The eleven records for each hydrogen-containing fit credit Wang *et al.*[S6] The four O–O records credit Falsig *et al.*,[S10] also cited in the dissertation for $O_2$ dissociation on Cu(111) (Table A2.1, row 51, ref. 108). The dissertation labels the generic non-hydrogenation pair “dehydrogenation.”

Table S2: RWGS energetics on the six (211) surfaces (eV): DFT reaction energies $\Delta e_r$, forward barriers from the BEP relations of table S1, and the descriptor coordinates.

| Step | Cu | Pd | Pt | Rh | Ag | Au |
|---|---|---|---|---|---|---|
| $H_2$ dissociation | −0.54 | −1.17 | −1.21 | −1.13 | +0.38 | +0.02 |
| $CO_2$ adsorption | −0.03 | −0.04 | −0.01 | −0.31 | −0.03 | −0.02 |
| $CO_2^*$ dissociation | +0.50 | +0.17 | −0.27 | −0.69 | +2.29 | +2.45 |
| CO desorption | +0.96 | +1.97 | +2.05 | +2.08 | +0.36 | +0.67 |
| $O^*{+}H^*$ | −0.75 | −0.60 | −0.32 | −0.14 | −1.73 | −1.72 |
| $OH^*{+}H^*$ | +0.23 | +0.12 | +0.10 | +0.49 | −0.72 | −0.83 |
| $H_2O$ desorption | +0.38 | +0.30 | +0.42 | +0.44 | +0.19 | +0.19 |
| *Forward barriers* $E_a$ | | | | | | |
| $CO_2^*$ dissociation (R5) | 1.26 | 1.17 | 1.06 | 0.95 | 1.73 | 1.77 |
| $H_2O^*$ dissociation (R6) | 0.88 | 0.95 | 0.96 | 0.73 | 1.45 | 1.51 |
| $OH^*$ dissociation (R7) | 1.51 | 1.41 | 1.23 | 1.11 | 2.14 | 2.14 |
| *Descriptors* | | | | | | |
| $E_{\mathrm{C}^*}$ | −0.63 | −2.62 | −1.58 | −2.66 | 1.22 | 0.71 |
| $E_{\mathrm{O}^*}$ | 1.43 | 2.10 | 1.77 | 1.09 | 2.63 | 3.09 |

Unadjusted electronic energies; the thermodynamic adjustment below was applied to Rh only. The reaction-energy rows follow their own step order, which differs from Table 2; for example, CO desorption here is the reverse of R3 there. The barrier rows use the numbering of Table 2; R1–R4 are barrierless in the adsorption direction. On Ag and Au the CO–O relation gives a $CO_2^*$ dissociation barrier below the reaction energy, so a generator for those metals should use $\max(E_a, \Delta e_r)$.

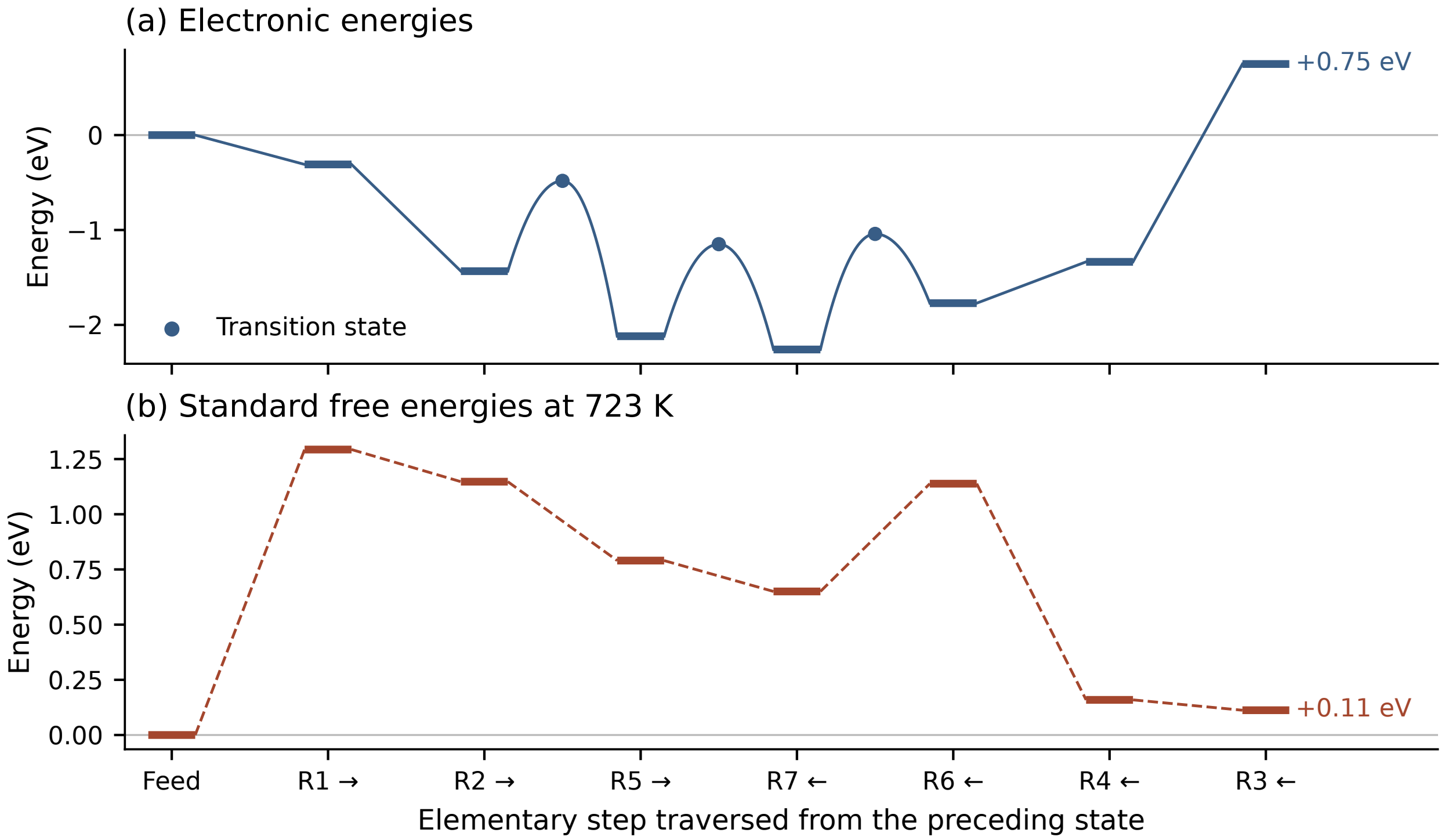


Figure S1: One stoichiometrically feasible sequence for $CO_2 + H_2 \rightarrow CO + H_2O$ in the RWGS mechanism, starting and ending with two vacant hydrogen and two vacant step sites. (a) DFT-derived reaction energies and barriers. (b) Standard free energies at 723 K after thermodynamic adjustment. Both panels use the inlet as the zero of energy; the net changes are +0.749 and +0.112 eV per turnover.

**Thermodynamic adjustment of RWGS.** The DFT energetics alone give an equilibrium constant several orders of magnitude too small (table S3, last column). Adsorption steps are assigned the full gas-phase standard entropy (immobile adsorbates), the net reaction energy is set to the 298 K value $\Delta H^\circ = 0.427$ eV through R5, and a redistribution of 0.65 eV that cancels around the cycle destabilizes $CO^*$ to relieve poisoning. This gives $\Delta E_3 = -1.43$, $\Delta E_5 = -0.36$ and $E_{a,r,5} = 1.31$ eV. The net reaction free energy is then

$$\Delta G^\circ_{\mathrm{net}}(T) \simeq 0.427\ \mathrm{eV} - T\left(4.3530 \times 10^{-4}\ \mathrm{eV\,K^{-1}}\right), \tag{S1}$$

with activities $a_i = p_i/(1\ \mathrm{bar})$. Each reverse rate constant follows from

$$\ln k_{r,j}(T) = \ln k_{f,j}(T) + \Delta G_j(T)/(k_B T),$$

so optimizing $(\ln A_j, E_{a,j})$ cannot violate detailed balance. Neglecting the temperature dependence of $\Delta H$ and $\Delta S$ leaves $K_{\mathrm{RWGS}} = 0.211109$ at 750 K, a reaction free energy 16.74 meV below the temperature-dependent NIST value.

Table S3: Equilibrium constants and conversions for RWGS.

| $T$ (K) | $\Delta G_{\mathrm{net}}$ (eV) | $K^{\mathrm{model}}$ | $K^{\mathrm{corr}}$ | $X^{\mathrm{model}}$ (%) | $X^{\mathrm{corr}}$ (%) | $K^{\mathrm{DFT}}$ |
|---|---|---|---|---|---|---|
| 700 | 0.122 | 0.132 | 0.110 | 26.6 | 24.9 | $4.1 \times 10^{-6}$ |
| 730 | 0.109 | 0.176 | 0.144 | 29.6 | 27.5 | $6.7 \times 10^{-6}$ |
| 750 | 0.101 | 0.211 | 0.170 | 31.5 | 29.2 | $9.3 \times 10^{-6}$ |
| 780 | 0.087 | 0.272 | 0.215 | 34.3 | 31.7 | $1.4 \times 10^{-5}$ |
| 800 | 0.079 | 0.319 | 0.249 | 36.1 | 33.3 | $1.9 \times 10^{-5}$ |

$K^{\mathrm{corr}} = \exp(-4577.8/T + 4.33)$ is an empirical correlation used for comparison. $X_{\mathrm{eq}} = \sqrt{K}/(1 + \sqrt{K})$ for an equimolar $CO_2$:$H_2$ feed. $K^{\mathrm{DFT}}$ uses the unadjusted reaction energies and zero reaction entropy.

**Stoichiometry.** For RWGS, $n = 12$ species (4 gas, 6 adsorbates, 2 vacant site types) and $m = 7$ steps. The left null space of the stoichiometric matrix $\mathbf{M}$ has dimension 5 (C, O and H balances and two site balances) and $\operatorname{rank} \mathbf{M} = 7 = m$, so the reaction energies determine all formation energies once five reference species are fixed. Under the pseudo-steady-state approximation the net rates must also satisfy the surface balances; for CO oxidation this leaves a single turnover, so the three net rates are fixed multiples of one another, and for RWGS the surface balances fix all seven net rates up to one turnover. Steady gas data therefore measure one net flux per mechanism and condition; forward and reverse rates enter only through how that flux depends on the conditions.

# S2 Reactor and observation models

**Surface balances.** Surface coverages $\mathbf{x}_*$ follow from the pseudo-steady-state balances on each adsorbate plus one site balance per site type at the local gas composition $\mathbf{x}_o$,

$$\mathbf{B}_s \mathbf{r}(\mathbf{x}_o, \mathbf{x}_*, T; \mathbf{p}) = \mathbf{0}, \qquad \mathbf{C}_s \mathbf{x}_* = \mathbf{b}_s, \tag{S2}$$

where $\mathbf{B}_s$ spans the independent rows of the surface stoichiometry, $\mathbf{C}_s$ assigns adsorbates to site types and $\mathbf{b}_s$ holds the site inventories (one type for CO oxidation; equal step and hydrogen inventories for RWGS).

**PFR.** The outlet composition at loading $W$ follows from

$$\frac{d\mathbf{f}}{dW} = \frac{\rho_a}{N_A}\, \mathbf{M}_o\, \mathbf{r}(\mathbf{x}, \ln \mathbf{k}), \tag{S3}$$

with molar flows $\mathbf{f}$, site density $\rho_a$ and gas stoichiometry $\mathbf{M}_o$; each loading is a separate steady-state run. The GC reading is $\mathbf{y}(W) = \mathbf{f}(W)/\sum_i f_i(W)$. Near CO depletion, the surface balances become stiff; the campaign integrates eq. (S3) with the surface balances as a singularly perturbed system using an implicit Radau method, and checks the result against the CIRCX solver[S12,S13] (section S6).

**Harrick cell.** The cell is an ideal well-mixed flow reactor balanced in moles per second at fixed pressure and temperature, with total outflow determined by the total molar balance. For the 500 K isotope switch, $V = 12.5$ mL, catalyst mass 0.35 g and $Q = 60$ actual $\mathrm{mL\,min^{-1}}$ give a residence time of 12.5 s. A controller reading of 60 standard $\mathrm{mL\,min^{-1}}$ would describe a different experiment.

**Infrared spectra.** The synthetic spectrum is a coverage-weighted sum of reference bands,

$$S(\nu, t) = \sum_i \theta_i(t) \sum_m \epsilon_{i,m}\, G(\nu;\, \nu_m,\, w_m), \tag{S4}$$

with unit-height Gaussians $G$. For the CO isotope switch the $^{12}\mathrm{CO}^*$ centers are 2070 and 1850 $\mathrm{cm^{-1}}$ and the $^{13}\mathrm{CO}^*$ centers 2020 and 1805 $\mathrm{cm^{-1}}$, with widths of 20 and 25 $\mathrm{cm^{-1}}$ and relative heights 1.0 and 0.6. Both bands scale with the same isotope-specific coverage, so the model supplies no independent measurement of atop and bridge populations. Measured band positions can shift with conditions.[S14] Eighteen wavenumbers with absorbance of at least 0.01

in the initial spectrum are sampled at ten times. In the steady IR-band experiments, band amplitudes are proportional to the $CO^*$ coverage (and, in the profiles, the $O^*$ coverage with coefficient 0.8).

**Isotope tracer.** At chemical steady state the label follows

$$\frac{d\mathbf{f}_{\mathrm{iso}}}{dt} = \mathbf{R}_{\mathrm{iso}}\mathbf{f}_{\mathrm{iso}} + \mathbf{b}_{\mathrm{in}}(t), \tag{S5}$$

where $\mathbf{f}_{\mathrm{iso}}$ are labeled fractions of each pool, $\mathbf{R}_{\mathrm{iso}}$ is assembled from the gross directional atom-transfer fluxes, pool inventories and gas outflow, and $\mathbf{b}_{\mathrm{in}}$ describes the feed switch. Isotope effects on the rate constants are neglected.

**Sampling and exposure.** For channel $k$ of instrument $m$, let $t_{mki}$ be the end of acquisition $i$, $\delta_{mk}$ the transport delay and $a_{mki}$ a normalized kernel for the exposure. The predicted reading averages the instantaneous response $h_{mk}$ over the exposure,

$$\hat{y}_{mki}(\mathbf{p}) = \int_0^\infty a_{mki}(s)\, h_{mk}(\mathbf{x}(t_{mki} - \delta_{mk} - s), \mathbf{p})\, ds. \tag{S6}$$

Interpolating a slow trace onto the times of a faster detector adds no observation.

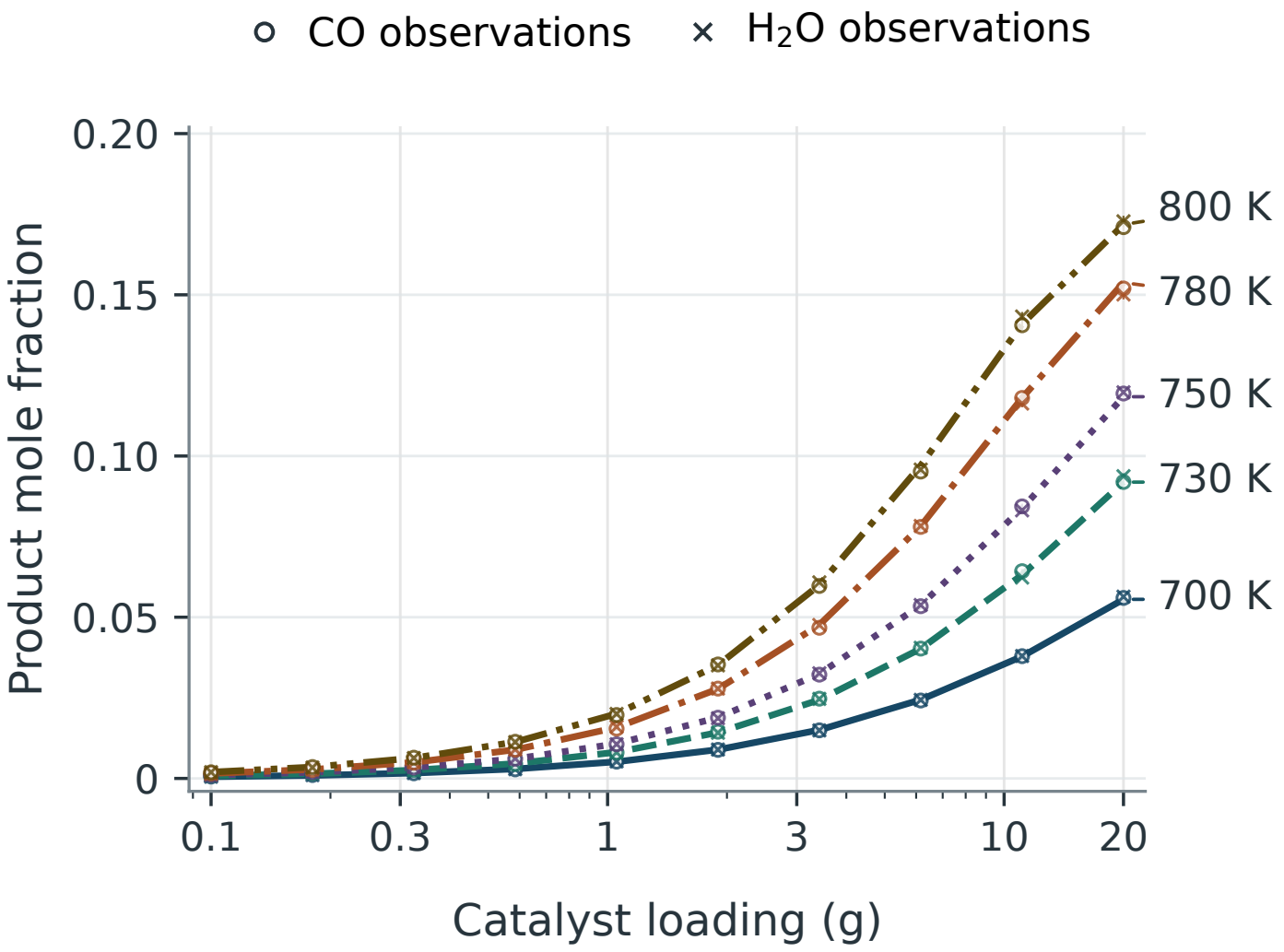


Figure S2: Synthetic RWGS data: CO and $H_2O$ outlet mole fractions at ten catalyst loadings and five temperatures, with equal step and hydrogen site inventories. Lines connect the noise-free values (CO and $H_2O$ coincide); markers show the synthetic readings with one standard deviation. At 20 g, $CO_2$ conversion is 11, 18, 24, 31 and 34% from 700 to 800 K.

## S3 Noise and readings below zero

Gas readings carry Gaussian noise with standard deviation $\sigma_i = \max(0.01|y_i|, 10^{-4})$ in mole fraction; band amplitudes and absorbances carry 0.01 absorbance units. The same standardized noise draws are used throughout, so that every design that shares a reading shares its noise. In the CO-oxidation IR-band and isotope experiments, noisy readings that fall below zero are reported as zero, as a detector would report them. A zero reading then carries the probability $\Phi[-\hat{y}_i(\mathbf{p})/\sigma_i]$ rather than a Gaussian density, where $\Phi$ is the standard normal cumulative distribution. The squared-residual misfit of Eq. 1 ignores this; using the correct likelihood moves the upper limit of the R3 profile from 0.852 to 0.838 eV (Figure 4a). The gas datasets used in the fits contain no clipped reading.

# S4 Fitting details

**CO oxidation.** Fits minimize Eq. 1 with Gaussian penalties on the log-prefactors (standard deviation 1, centered on the transition-state value at 500 K) and on the R2 and R3 barriers, the latter centered on each start with a width of 0.5 eV, using bounded trust-region least squares. Five starts are used per dataset. The 500 K gas fit gives $\chi^2 = 17.21$ over 30 readings. With the IR bands added, the R3 barrier moves from its start by up to 0.177 eV in the committed run; because each fit stops on a step-size test along a weakly determined direction, this distance is not reproducible across computers and should not be read as information the bands add about R3.

**RWGS.** Rate constants are first fitted separately at each temperature (largest error in $\ln k_5$ across starts, 0.00490), then $(\ln A_j, E_{a,j})$ for R5–R7 jointly across temperatures, with and without a Gaussian penalty on the three fitted log-prefactors, centered on their Eyring values at 750 K and equivalent to a standard deviation of about 0.37 in $\ln A$ relative to the 200 gas readings; R1–R4 are held at their true values. Profiles of the R5 barrier refit all thirteen other kinetic coordinates at each grid point. With the penalty, both limits lie between converged refits. Without it, the upper limit does too; the refits nearest the lower limit stopped at their iteration limit while still improving, and because such a refit can only overestimate the misfit, that limit is bracketed between 0.925 and 0.935 eV.

# S5 Isotope-switch details

**CO oxidation on Pt at 500 K.** The labeled $CO^*$ pool exchanges with the gas through adsorption and desorption fluxes that are about $10^{11}$ times the reaction flux. Independent TCAT and CIRCX calculations of the heavy fraction of surface CO agree at all ten acquisition times, and the predicted absorbances differ from pure washout by at most 0.074 noise standard deviations. Fitting the 500 K gas data together with the isotope spectra illustrates

why this matters. With the absorbance scale fixed, the R3 barrier has two local solutions, $0.81 \pm 0.65$ and $1.100 \pm 0.054$ eV, whose penalized negative log likelihoods differ by 0.20; the gas data alone give $0.801 \pm 0.491$ eV. Multiplying the predicted absorbances of the second solution by 1.0018 brings the two spectra within $0.0012\sigma$ of each other: the apparent second solution is a calibration effect, not kinetic information. Fitting the absorbance scale together with the kinetics leaves a single solution, $0.80 \pm 0.45$ eV, no better determined than from gas data alone. Uncertainties are local standard deviations from the inverse Hessian.

**Slow-exchange CO switch.** This system has its own generating constants, which are $k_{\mathrm{des}} = 0.0150\ \mathrm{s}^{-1}$, CO conversion 0.20, $CO^*$ site fraction 0.65, residence time 12.5 s, 500 K and 1 bar, with an equimolar total CO and $O_2$ feed and passive carbon labeling at chemical steady state. Over 240 s, GC returned five paired CO and $CO_2$ readings with 0.5 s windows; MS sampled each of two channels every 4 s with 0.30 s exposures and a 0.8 s offset between channels; isotope-resolved DRIFTS returned two partially overlapping bands in each of 11 spectra with 4 s exposures, including one before the switch. The response matrices are fixed synthetic inputs,

$$\mathbf{F}_{\mathrm{MS}} = \begin{pmatrix} 1 & 0.12 \\ 0.015 & 0.88 \end{pmatrix}, \qquad \mathbf{E}_{\mathrm{IR}} = \begin{pmatrix} 1 & 0.075 \\ 0.055 & 0.93 \end{pmatrix},$$

with MS rows for nominal $m/z$ 29 and 45 and columns for gas $^{13}CO$ and $^{13}CO_2$, and IR rows for the light and heavy band windows and columns for surface $^{12}CO^*$ and $^{13}CO^*$. The 0.015 coefficient is an assumed cross-talk term. An inert-tracer switch constrained the residence time and MS delay, and a reference spectrum constrained a common absorbance scale factor; each fit used the same calibration data.

The profiled target was $k_{\mathrm{des}}$ at 500 K, with conversion, total $CO^*$ coverage, residence time, MS delay and absorbance scale refitted at each point. The steady-state family fixes the oxygen-to-vacancy ratio among CO-free sites, the $O_2$ recombination coefficient, the site

inventory and the overall equilibrium constant. At fixed conversion the bulk GC mean is independent of $k_{\mathrm{des}}$ and of the total $CO^*$ coverage throughout this family, which is why GC alone gives a flat profile.

For the repeated-noise study, 256 independent noise realizations were generated at the same kinetics, with designs sharing observations wherever their schedules overlapped. For each realization, nominal 95% intervals were assessed with the observed Hessian, with the expected information $\mathbf{J}^\intercal\mathbf{J}$, and with a profile likelihood-ratio test at the generating rate. For the three-instrument fit, each method included the true value in 246 of 256 realizations (96.1%); for GC with the four late spectra the counts were 252, 251 and 246. A second set of 256 realizations gave 242 for the three-instrument fit (488 of 512 overall) and reduced the error from 0.00705 to 0.00328 $s^{-1}$ when the four spectra were moved to the rise. The Monte Carlo standard error at 95% coverage is 1.4 percentage points. Simultaneous coverage of the labeled surface trajectory was not assessed.

# S6 Map of results to reproduction notebooks

The campaign repository (`https://github.com/TransientCatalysis/tcat-campaign-identifiability`, release v1.0.0[S15]) holds the fixed inputs with their SHA-256 checksums, the pipeline scripts for the expensive calculations, and one notebook per topic. Each notebook registers every number it produces with a tolerance band; a script collects them into the file of macros that typesets every number in the paper and this document, and the build fails if a number is missing or has drifted.

Table S4: Where each result is computed.

| Notebook | Paper items |
| --- | --- |
| 00 Mechanisms | Tables 1, 2; fig. S1 and table S3; stoichiometric rank |
| 00a Input energies | Tables S1 and S2; energy provenance |
| 01 Synthetic data | Figure 1; fig. S2; noise draws |
| 02 Identifiability | Figures 2, 5 |
| 03 CO-oxidation recovery | Table 5; Figure 3a; isotope-switch fits (section S5) |
| 04 RWGS recovery | Table 6; Figure 3b |
| 05 Profiles | Figure 4; R5 and R3 limits (section S3) |
| 06 Design | Loading near the depletion front; Table 7 |
| 07 Isotope switch | Table 8; Figures 6, 7; repeated-noise study |
| 08 Verification | RWGS forward model against the CIRCX 80-digit reference; CO oxidation at 500 K against the TCAT reference table on which CIRCX was validated (not an independent recomputation) |


\end{document}